\documentclass[journal]{IEEEtran}
\pdfoutput=1

\usepackage{cite}
\usepackage{amsmath,amssymb,amsfonts}
\usepackage{graphicx}
\usepackage{textcomp}
\usepackage{xcolor}
\usepackage{listings}
\usepackage{booktabs}
\usepackage{adjustbox}
\usepackage{makecell}
\usepackage{bm}

\definecolor{accessblue}{rgb}{0.0, 0.22, 0.55}
\definecolor{codegreen}{rgb}{0,0.6,0}
\definecolor{codegray}{rgb}{0.5,0.5,0.5}
\definecolor{codepurple}{rgb}{0.58,0,0.82}
\definecolor{backcolour}{rgb}{0.98,0.98,0.98}

\lstdefinestyle{ieee-style}{
    backgroundcolor=\color{backcolour},
    commentstyle=\color{codegreen},
    keywordstyle=\color{magenta},
    numberstyle=\tiny\color{codegray},
    stringstyle=\color{codepurple},
    basicstyle=\ttfamily\footnotesize,
    breaklines=true,
    captionpos=b,
    keepspaces=true,
    numbers=none,
    numbersep=5pt,
    showspaces=false,
    showstringspaces=false,
    showtabs=false,
    tabsize=2,
    frame=tb,
    rulecolor=\color{black}
}

\usepackage{authblk}

\makeatletter
\let\lst@floatdefault\lst@float
\makeatother

\lstdefinelanguage{VKPython}{
    language=Python,
    morekeywords={self, vc, vd, @vd},
    deletekeywords={float, int},
}

\def\BibTeX{{\rm B\kern-.05em{\sc i\kern-.025em b}\kern-.08em
    T\kern-.1667em\lower.7ex\hbox{E}\kern-.125emX}}

\usepackage[colorlinks=true, allcolors=accessblue]{hyperref}

\newif\ifarxiv \arxivtrue 
\ifarxiv
  \makeatletter
  \let\arxiv@origmakecaption\@makecaption
  \def\arxiv@tablestr{table}
  \long\def\@makecaption#1#2{%
    \ifx\@captype\arxiv@tablestr
      \par\begingroup\normalfont\footnotesize
        {\centering #1\par} 
        #2\par 
      \endgroup
      \vspace{0.5\baselineskip}%
    \else
      \arxiv@origmakecaption{#1}{#2}%
    \fi}
  \makeatother
\fi

\begin{document}

\title{vkdispatch: Cross-Platform GPU Code Generation and Fused FFTs in Python}

\author[1]{Shahar Sandhaus}
\author[1]{Holger M\"uller}
\author[1,2,*]{Petar N. Petrov}

\affil[1]{Department of Physics, University of California, Berkeley, Berkeley, CA, USA}
\affil[2]{Institute of Science and Technology Austria, Klosterneuburg, Austria}
\affil[*]{Corresponding author: \href{mailto:ppetrov@berkeley.edu}{ppetrov@berkeley.edu}}

\markboth{Sandhaus \MakeLowercase{\textit{et al.}}: vkdispatch: Cross-Platform GPU Code Generation and Fused FFTs in Python}%
{Sandhaus \MakeLowercase{\textit{et al.}}: vkdispatch: Cross-Platform GPU Code Generation and Fused FFTs in Python}

\maketitle

\begin{abstract}
Writing custom, high-performance graphics processing unit (GPU) kernels in Python typically forces a trade-off between embedding separate-source device code and relying on heavyweight compiler stacks with opaque intermediate representations. We present vkdispatch, an open-source Python library that combines lightweight source-code generation with an asynchronous C++ Vulkan execution engine, alongside CUDA and OpenCL backends, for cross-platform GPU computing. Rather than lowering Python through a complex compiler pipeline, vkdispatch traces Python execution at runtime to emit readable OpenGL Shading Language, CUDA, or OpenCL kernels with a transparent, near-direct mapping to the generated device code. This staging model turns ordinary Python into a meta-programming language for kernel specialization and fusion. Using this capability, we build a fast Fourier transform (FFT) engine that fuses custom spectral operations and strided or sparse memory mappings directly into the transform stages. Across benchmarks on NVIDIA and Apple GPUs, vkdispatch achieves throughput comparable to cuFFT, VkFFT, and our cuFFTDx-based kernels on contiguous transforms, while achieving higher throughput in several large strided and padded 2D convolution workloads, including when targeting the CUDA backend. Finally, we apply vkdispatch to develop tm2d, a cryo-electron microscopy 2D template-matching package that pairs fused FFT cross-correlations with custom projection and reduction kernels across workstation and laptop GPUs.

\end{abstract}


\section{Introduction}
\label{sec:introduction}

Advances in graphics processing unit (GPU) hardware and software have driven a surge in GPU-accelerated scientific computing. A growing number of domain scientists seek to incorporate GPU acceleration into their workflows to increase the scale and scope of their research. This trend is reflected in the widespread adoption of Python as one of the primary high-level languages for scientific computing, chosen for its accessibility and extensive library support~\cite{numpy,scipy}. However, writing custom, high-performance GPU kernels in Python remains a significant challenge, particularly for research groups without dedicated GPU-programming specialists.

In C++, NVIDIA's Compute Unified Device Architecture (CUDA) serves as a largely unified solution across the full range of GPU programming complexity: users can invoke optimized library routines for common numerical tasks, author custom kernels with fine-grained control over device resources, and mix both freely within a single toolchain when targeting NVIDIA hardware. Python, by contrast, is an interpreted language that does not natively integrate a specialized device compiler into its runtime. GPU libraries for Python must therefore bridge an inherent abstraction gap between high-level, dynamically typed host code and low-level, statically compiled device code. The engineering choices made at this boundary place each library in a particular region of the design space, privileging some combination of usability, performance, generality, and portability at the expense of others. The result is not a single CUDA-like solution but a landscape of complementary tools, each occupying a different niche.

One algorithm which occupies an under-served niche in this area is 2D template matching in cryo-electron microscopy (cryo-EM) \cite{rickgauer2017,cistem}. For a fully efficient implementation, it demands a combination of custom GPU kernels, asynchronous multi-threaded kernel submission, manual memory management, optimized GPU reductions, and fused fast Fourier transform (FFT) operations. This set of requirements is not easily met with any of the existing GPU programming libraries.

Three broad classes of Python GPU libraries illustrate the trade-offs that must be balanced. The simplest are \emph{array-oriented} libraries, which provide high-level array interfaces backed by pre-compiled, vendor-optimized kernels; they excel at productivity for supported operations but offer relatively limited avenues for authoring custom kernels. When custom device code is required, Python GPU libraries generally follow one of two programming models~\cite{dualsinglesource}: \emph{separate-source} systems, in which kernels are written as a separate GPU language and explicitly compiled in the host language (Python), and \emph{single-source} systems, in which kernels are authored as functions written in a Python dialect directly alongside the host Python code and lowered to device code by the library automatically. While separate-source approaches can expose the full capabilities of the underlying backend, they require users to coordinate host-side Python logic with a second language and toolchain, raising the barrier to entry. Additionally, non-trivial kernels such as reductions or FFTs often require the user to write the entire implementation, introducing a further expertise requirement.  Single-source libraries offer a more unified authoring experience by translating Python functions into device code, but they are typically built on sophisticated compiler stacks (e.g., LLVM-based lowering or custom intermediate representations). 

Extending such compiler internals to support composable, fused FFT primitives is impractical for small domain teams. Existing Python bindings for device-side FFTs expose these primitives at a low level, giving users direct control over, and responsibility for, global memory movement, data layout, and resource tuning rather than providing a managed, composable abstraction. Furthermore, whereas large array and machine-learning frameworks mitigate Python launch overhead through native C++ asynchronous dispatchers for built-in tensor operations, lower-level Python libraries aimed at authoring and orchestrating custom kernels generally perform command submission directly on the Python thread, leaving fine-grained multi-kernel pipelines sensitive to interpreter overhead and Global Interpreter Lock (GIL) serialization.

To address this gap, we present \textbf{vkdispatch}\footnote{\url{https://github.com/sharhar/vkdispatch}}, an open-source GPU compute library aimed at Python-fluent domain scientists who need transparent, customizable, and portable kernel generation, paired with an efficient asynchronous kernel submission system. Rather than relying on a heavyweight compiler stack like other single-source libraries, vkdispatch generates readable backend kernels transparently at runtime from Python-authored code, allowing the generated device code to be directly inspected, modified, or reused in external projects. vkdispatch is intended for research settings in which users must handcraft specialized GPU kernels, such as domain-specific transforms, custom reductions, or fused FFT pipelines. In these settings, users benefit from composing and fusing the generated code using familiar Python idioms across diverse hardware platforms.

To demonstrate the meta-programming capabilities of vkdispatch, we implement a complete FFT engine and characterize its performance on 1D and 2D convolution workloads. On NVIDIA hardware, vkdispatch generally matches, and on certain fused workloads achieves higher throughput than, our baselines built with CUDA-based libraries (cuFFT~\cite{cufft} and cuFFTDx~\cite{cufftdx}) as well as the Vulkan-based library VkFFT~\cite{vkfft}. On Apple hardware, vkdispatch performs similarly to VkFFT, with advantages in some large strided cases. Additional gains arise from kernel fusion, which lowers memory traffic by combining FFTs with surrounding operations. We analyze these results in detail in Section~\ref{sec:fft}.

Finally, we use this FFT engine to accelerate 2D template matching workflows, achieving a highly performant implementation that introduces new features and even allows researchers to perform simple template matching tasks on their MacBooks.

The remainder of this paper is structured as follows. Section~\ref{sec:related_work} contextualizes vkdispatch within the broader landscape of GPU computing in Python. Section~\ref{sec:architecture} describes the GPU runtime architecture. Section~\ref{sec:codegen} details the runtime code generation mechanism and provides illustrative examples. Section~\ref{sec:fft} presents the FFT engine with performance and accuracy benchmarks. Section~\ref{sec:cryoem} demonstrates a practical implementation of our FFT library by accelerating 2D template matching, a demanding image cross-correlation procedure in cryo-electron microscopy. Section~\ref{sec:conclusion} is the paper's conclusion.

\section{Related Work}
\label{sec:related_work}

vkdispatch lies at the intersection of Python-based GPU programming systems and runtime-generated FFT libraries. Existing tools in these areas provide important capabilities for GPU-accelerated scientific computing, but they make different trade-offs among usability, transparency, portability, and control over generated device code.

\subsection{Python-based GPU Programming Systems}

Python GPU libraries span a range of abstraction levels. Array-oriented libraries such as CuPy~\cite{cupy}, PyTorch~\cite{pytorch}, and TensorFlow~\cite{tensorflow} provide high-level interfaces backed by optimized GPU kernels, and frameworks such as PyTorch, TensorFlow, and JAX~\cite{jax} also employ native C++ runtimes with asynchronous dispatch that release the GIL during standard tensor operations. These systems are highly productive when workloads can be expressed using existing array or tensor operations. Although some libraries provide extension mechanisms (for example, CuPy's elementwise fusion decorator \texttt{@cupy.fuse} and separate-source CUDA strings \texttt{RawKernel}), authoring workloads that require custom memory access patterns, specialized reductions, or fused domain-specific transforms generally falls outside their high-level abstractions and relies on separate-source device code.

A lower-level approach is used by separate-source systems such as PyCUDA and PyOpenCL~\cite{pyopenclandpycuda}, in which users write device kernels explicitly in CUDA C or OpenCL C and invoke them from Python. Vulkan-based frameworks such as Kompute~\cite{kompute} similarly expose GPU compute capabilities while reducing boilerplate associated with device selection, memory management, and command submission. These systems give expert users direct control over the underlying execution model, but they also require coordination between Python host code and a separate device language. This makes advanced custom kernels less accessible to domain scientists who are fluent in Python but not necessarily experienced GPU programmers.

Single-source systems instead allow kernels to be written as Python functions and lowered automatically to GPU-executable code. Numba~\cite{numba} and NVIDIA Warp~\cite{warplang} provide Python-facing kernel programming models for NVIDIA GPUs, while Taichi~\cite{taichi} supports multiple backends through its own compiler infrastructure. JAX~\cite{jax} and Triton~\cite{triton} also generate optimized device code from Python-facing programs, although their programming models are shaped by staged array transformations and block-based kernel definitions, respectively. These systems offer powerful compiler-driven optimization and a more unified authoring experience than separate-source approaches. However, they generally depend on sophisticated lowering pipelines, custom intermediate representations, or restricted Python dialects, which can make the generated code difficult to inspect, modify, or reuse outside the framework.

vkdispatch occupies a complementary point in this design space. Like single-source systems, it allows GPU kernels to be authored from Python. Like separate-source systems, it exposes readable backend source code that can be inspected, modified, or reused directly. Its emphasis is not on whole-program compiler optimization, but on lightweight runtime code generation, portability across backends, and transparent construction of specialized kernels for scientific workloads.

\subsection{Generated and GPU FFT Libraries}

The FFT has long been a central example of performance-sensitive, architecture-dependent code generation. FFTW~\cite{fftw} established the importance of runtime planning and workload-specific specialization by benchmarking candidate implementations and assembling optimized codelets for particular transform sizes and hardware configurations. This idea of specialization has strongly influenced later FFT libraries, including those targeting GPUs.

On NVIDIA hardware, cuFFT remains the standard reference for high-performance GPU FFT execution~\cite{vkfft,cufft}. Its plan-based interface provides mature and highly optimized routines; because it is distributed as a precompiled library, however, it offers limited opportunities for users to inspect, modify, or fuse the underlying computation with surrounding operations. While cuFFT and nvmath-python~\cite{nvmath_python} also support load and store callbacks (prologs and epilogs) to fuse elementwise preprocessing or postprocessing into an individual transform, fusing multiple transform stages (such as a forward FFT, spectral operation, and inverse FFT) within a single kernel requires a device-side interface. 

NVIDIA's cuFFTDx~\cite{cufftdx} addresses these fusion use cases by enabling device-side FFT execution within custom CUDA kernels, and nvmath-python~\cite{nvmath_python} exposes these device-side primitives to Python via Numba-CUDA kernels. Both cuFFTDx and nvmath-python give users direct control over global memory access, thread-to-data mapping, and data movement. While this design offers substantial flexibility for CUDA developers, it requires additional manual orchestration and GPU-programming effort compared to higher-level fused interfaces.

VkFFT~\cite{vkfft} is the most directly relevant cross-platform FFT library. It demonstrates that runtime-generated FFT kernels can achieve performance competitive with CUDA-based implementations while targeting multiple GPU backends from a single codebase. Like vkdispatch, VkFFT uses runtime source generation and native backend compilation. However, VkFFT's code generation system is internal to the FFT library and is not exposed as a general Python-facing mechanism for user-defined GPU kernels.

vkdispatch builds on the broader principle that runtime specialization can produce efficient GPU code, but applies it to a more general Python-based programming model. Its FFT engine serves both as a performance-critical primitive and as a demonstration of the library's transparent code-generation approach: users can construct, inspect, modify, and fuse generated kernels directly from Python while retaining portability across supported backends.

\section{Runtime Architecture}
\label{sec:architecture}

Kernel code generation is only one component of GPU library performance. For workloads built from many GPU operations, CPU-side overhead from kernel launches, memory transfers, synchronization, and resource management can also become a limiting factor. This issue is especially important in Python, where interpreter overhead and the Global Interpreter Lock (GIL) can make it difficult to drive modern GPU APIs efficiently from the Python thread alone.

vkdispatch addresses this problem primarily through its native Vulkan backend. Rather than issuing all GPU commands directly from Python, the Vulkan backend uses a C++ runtime that moves command recording, submission, synchronization, and resource management into native worker threads. This design allows Python code to enqueue GPU work quickly while the backend manages the latency-sensitive execution path asynchronously. vkdispatch also provides lighter-weight CUDA and OpenCL backends, implemented in Python using \texttt{cuda-python} and PyOpenCL, which extend the same programming model and code-generation system to additional GPU ecosystems.

This section describes the runtime architecture of vkdispatch. We first summarize the roles of the supported backends, then explain why Vulkan serves as the primary native runtime target. We then describe the asynchronous Vulkan execution engine, its user-visible transfer semantics, its automatic synchronization system, and its memory-management strategy.

\subsection{Backend Roles}

vkdispatch supports three runtime backends: Vulkan, CUDA, and OpenCL. All three backends share the same Python-facing programming model and code-generation interface, allowing the same high-level user code to target multiple GPU ecosystems. However, they play different architectural roles within the system.

The Vulkan backend is the default and most complete runtime implementation. It is backed by a custom native C++ execution engine and supports the full set of advanced runtime features, including low-overhead asynchronous dispatch, automated synchronization, multi-device command submission, and hardware-sampled image objects (the benchmarks in this paper focus on single-device buffer compute). Because these features are implemented in the native runtime rather than in Python, Vulkan serves as the primary backend for overhead-sensitive and highly dynamic workloads.

The CUDA and OpenCL backends are intentionally lighter-weight. They are implemented as pure Python runtime layers on top of \texttt{cuda-python}~\cite{cuda_python} and PyOpenCL, respectively. These backends extend vkdispatch's portability, allow the CUDA and OpenCL code-generation paths to be exercised using the same Python abstractions and unit tests as the Vulkan path, and provide useful execution targets for workloads in which kernel runtime dominates host-side launch overhead. In this paper, they also demonstrate that vkdispatch's source-generation model is not tied exclusively to Vulkan.

These backends currently expose a narrower feature set than the Vulkan backend. They do not implement all advanced runtime capabilities, such as multi-device execution and image support, and they are not intended to match the native Vulkan runtime on overhead-sensitive workloads. Among the two, the CUDA backend has received more engineering attention because of CUDA's central role in scientific computing. While all three backends exchange host data natively using standard NumPy \texttt{ndarray} objects, the CUDA backend additionally supports zero-copy device interoperability with external CUDA libraries (such as CuPy and PyTorch) through the \texttt{\_\_cuda\_array\_interface\_\_} protocol.

\subsection{Vulkan as the Native Runtime Target}

Vulkan was chosen as the primary runtime target because it combines cross-vendor portability with deployment advantages that are particularly useful for Python packages. CUDA-based Python libraries are often tied to specific toolkit versions, requiring users either to compile from source against a local CUDA installation or to choose version-specific binary distributions. By contrast, Vulkan's application binary interface is designed for backward compatibility, allowing a single compiled backend to remain usable across driver updates and hardware generations without recompilation. This makes Vulkan an attractive foundation for a portable binary Python package.

These deployment advantages would not be sufficient if Vulkan imposed a large performance penalty. However, prior work has shown that Vulkan compute can be competitive with CUDA for demanding numerical workloads~\cite{vkfft,nvidia_vulkan_ml}. vkdispatch therefore treats Vulkan not merely as a compatibility layer, but as the backend where the most complete runtime engineering is concentrated.

\subsection{Asynchronous Native Dispatch}

A direct Python implementation of a GPU runtime would place driver calls, command recording, and submission logic on the Python thread. For applications that issue many kernels or transfers, this would make interpreter overhead and GIL serialization part of the critical execution path. The Vulkan backend avoids this by using a producer-consumer architecture implemented in native C++.

When a user launches a shader, the Python call does not immediately record and submit the corresponding Vulkan commands. Instead, it packages the required execution state, including the pipeline, bound resources, push constants, and dispatch dimensions, into a lightweight work descriptor. This descriptor is handed to the native runtime, allowing control to return quickly to the Python interpreter.

Dedicated worker threads in the native backend consume these queued work descriptors and perform the latency-sensitive tasks required for execution. These tasks include command-buffer acquisition, descriptor binding, push-constant setup, and dispatch recording. A separate submission stage batches completed command buffers and tracks GPU progress using timeline semaphores. By moving this work out of the Python thread, vkdispatch can launch large numbers of operations while reducing the amount of CPU-side scheduling work visible to Python.

This design is particularly important for workloads built from many dependent GPU operations, such as reductions, FFT pipelines, and template-matching workflows. In these cases, overall performance depends not only on the efficiency of each generated kernel, but also on the ability of the host runtime to feed the GPU without repeatedly returning to a serialized Python launch path, as demonstrated in the single-particle template-matching workload in Section~\ref{sec:async_tm2d}.

\subsection{Host--Device Transfer Semantics}

Most kernel launches in vkdispatch behave asynchronously from the host perspective. After work is enqueued, the Python thread can continue executing while the native runtime records and submits the corresponding GPU commands. The main user-visible operations that remain synchronous are explicit transfers from device memory back to host memory.

Across all backends, host--device transfers operate directly on standard NumPy arrays. Device-to-host reads are blocking: a read call returns a typed NumPy \texttt{ndarray} only after all prior queue-ordered work required for the readback has completed, the requested data have been copied into a host-visible staging buffer, and the result has been transferred into host memory. Semantically, this behavior is similar to a conventional blocking \texttt{cudaMemcpy} from device to host.

Host-to-device writes accept NumPy arrays (or buffer-compatible host objects) and are partially asynchronous. User data are first copied synchronously into a host-visible staging allocation. The runtime then records and submits a GPU transfer from the staging buffer into device memory. The CPU-side staging copy is therefore synchronous, while the device-side transfer proceeds asynchronously on the GPU, analogous to \texttt{cudaMemcpyAsync} from pageable host memory.

\subsection{Automatic Synchronization}

Vulkan requires explicit synchronization between operations that access shared resources. Incorrect ordering of reads and writes can produce undefined behavior, while conservative synchronization can unnecessarily reduce concurrency. Manual hazard management is therefore both important and error-prone, especially for users who are not experts in GPU memory models.

vkdispatch handles this synchronization automatically in the Vulkan backend by combining access metadata captured during code generation with runtime hazard tracking. While a shader function is traced, reads, writes, and atomic operations on bound buffer objects record per-binding read/write flags in the shader's metadata, which are attached to each descriptor set when buffers are bound. During command-buffer recording, the native barrier manager tracks each buffer's prior access state and inserts a compute-to-compute \texttt{VkBufferMemoryBarrier} whenever a dispatch involves a write hazard (read-after-write, write-after-read, or write-after-write), omitting barriers between consecutive read-only accesses; ordering across separate command-buffer submissions is enforced by timeline semaphores.

This approach gives vkdispatch users sequentially consistent behavior from the Python perspective while preserving the explicit synchronization model required by Vulkan. Users can compose kernels and memory operations using ordinary Python control flow, while the runtime translates those operations into correctly ordered Vulkan command streams.

\subsection{Memory Management}

Vulkan exposes explicit device-memory allocation and binding. GPU devices also typically impose limits on the number of simultaneously active allocations, so applications are expected to sub-allocate from larger memory blocks rather than treat each buffer or image as an independent allocation. This is especially important for dynamic Python workloads, where many temporary arrays, buffers, or images may be created and destroyed over the course of a computation.

vkdispatch delegates this low-level allocation strategy to AMD's Vulkan Memory Allocator (VMA)~\cite{vma}. VMA manages block allocation, sub-allocation, and coalescing of freed memory regions for all Vulkan buffer and image allocations used by the backend. This reduces implementation complexity while allowing vkdispatch to support dynamic allocation patterns without exposing Vulkan's memory-management details to the user. Because generated shaders use 32-bit integer arithmetic for buffer indexing, vkdispatch conservatively restricts each buffer to at most $2^{30}$ elements to reduce the risk of integer overflow in intermediate index calculations. For 32-bit floating-point data, this corresponds to an upper bound of $4~\mathrm{GiB}$ per buffer. The corresponding byte limit depends on the element type and is additionally subject to device-specific resource limits. Multiple buffers may be allocated simultaneously.

Together, the asynchronous dispatch engine, automatic synchronization system, and VMA-backed allocation layer allow the Vulkan backend to provide a Python-facing programming model while retaining the explicit control needed for efficient GPU execution.

\section{Runtime Code Generation} \label{sec:codegen}

A central design goal of vkdispatch is to let Python-fluent users define GPU kernels directly in Python while keeping the generated device program transparent and inspectable. Rather than parsing Python into a large intermediate representation and lowering a restricted language subset through a compiler stack, vkdispatch treats ordinary Python execution itself as the code-generation process. Kernel functions are executed by the Python interpreter at generation time, but their arguments are tracing objects whose overloaded operators emit backend source code as the function runs.

In the primary Vulkan path, this process streams GLSL source directly into an internal program buffer. Arithmetic, indexing, assignments, and other operations on tracing objects immediately append the corresponding GLSL fragments or statements. By the time the Python function returns, the shader body has already been constructed as source text. On the Vulkan backend, this GLSL source is compiled in-process to SPIR-V using the linked \texttt{glslang} library and lowered into a device compute pipeline; the same tracing model emits CUDA~C++ and OpenCL~C for the other backends, which are compiled at runtime via NVRTC (producing CUBIN or PTX loaded through \texttt{cuda-python}) and PyOpenCL's \texttt{cl.Program.build()}, respectively. Compiled pipelines are built lazily on first invocation and cached in memory, while parameterized generators such as the FFT and convolution shader factories additionally memoize generated kernels by configuration so repeated dispatches incur no regeneration or recompilation overhead. Because Python tracing executes in a single forward pass without constructing or optimizing a multi-pass intermediate representation, source emission is lightweight, and one-time backend shader compilation is amortized across the $10^4$--$10^6$ dispatches typical of iterative scientific pipelines and batched transforms.

This design has three important consequences. First, Python variables inside a shader function do not automatically behave like mutable GPU variables; unless explicitly materialized, they represent symbolic expressions that are inlined into the emitted source. Second, native Python control flow executes at generation time and therefore cannot directly represent shader control flow. Third, that same staging boundary makes ordinary Python a powerful meta-programming language for kernel specialization, fusion, and code generation.

Because generation occurs through normal Python execution, vkdispatch can also report many code-generation errors as localized Python exceptions at the point where invalid shader syntax is requested. This keeps the mapping between user code and emitted backend code relatively direct and avoids requiring users to interpret a separate low-level compiler intermediate representation simply to understand what kernel was generated.

\subsection{Variable and Expression Semantics}

The streaming model fundamentally changes the meaning of variables inside a shader definition. In ordinary Python, assigning an expression to a variable binds that name to a value. In vkdispatch, however, assigning an expression involving tracing objects usually creates a symbolic expression that will be emitted wherever that Python name is later used. Understanding this distinction between symbolic expressions and explicit mutable registers is essential for writing correct and efficient kernels.

\subsubsection{Symbolic Expressions and Mutable Registers}

If a user writes \texttt{tid = vc.global\_invocation\_id().x}, then \texttt{tid} refers to the symbolic GLSL expression \texttt{gl\_GlobalInvocationID.x}. It is therefore not an independent mutable variable, but an alias for that built-in expression. Attempting to update it in place is interpreted as an attempt to modify the built-in itself, which is invalid. Listing~\ref{code:tid-rebind} illustrates this behavior.

\begin{lstlisting}[language=VKPython, caption={Incorrectly reassigning a value to a variable. {\href{https://sharhar.github.io/vkdispatch/shader_playground.html\#code=aW1wb3J0IHZrZGlzcGF0Y2ggYXMgdmQKaW1wb3J0IHZrZGlzcGF0Y2guY29kZWdlbiBhcyB2Ywpmcm9tIHZrZGlzcGF0Y2guY29kZWdlbi5hYmJyZXZpYXRpb25zIGltcG9ydCAqCgpAdmQuc2hhZGVyKCkKZGVmIHNoYWRlcl9leGFtcGxlKGJ1ZmY6IEJ1ZmZbZjMyXSwgYmlhczogQ29uc3RbZjMyXSk6CiAgICB0aWQgPSB2Yy5nbG9iYWxfaW52b2NhdGlvbl9pZCgpLnggCiAgICB0aWQgKz0gNSAjIEV4Y2VwdGlvbiByYWlzZWQgaGVyZQogICAgYnVmZlt0aWRdID0gMQoKcHJpbnQoc2hhZGVyX2V4YW1wbGUp&be=glsl&ss=32&sse=1&wsx=1024&wsy=1024&wsz=64&wi=1024&wcx=65535&wcy=65535&wcz=65535&sm=65536}{Online Demo}}}, label={code:tid-rebind}]
# In Python using vkdispatch
tid = vc.global_invocation_id().x 
tid += 5 # Exception raised here
buff[tid] = 1

# GLSL interpretation of Python code
gl_GlobalInvocationID.x += 5; 
buf1.data[gl_GlobalInvocationID.x] = 1;
\end{lstlisting}

To create a mutable GPU variable, the expression must be explicitly materialized with \texttt{to\_register()}. This causes vkdispatch to emit a local-variable declaration in the generated shader and bind the current expression to that register. Subsequent updates then apply to the register rather than to the original symbolic expression, as shown in Listing~\ref{code:tid-rebind-correct}.

\begin{lstlisting}[language=VKPython, caption={Correctly creating and using a mutable variable (register). {\href{https://sharhar.github.io/vkdispatch/shader_playground.html\#code=aW1wb3J0IHZrZGlzcGF0Y2ggYXMgdmQKaW1wb3J0IHZrZGlzcGF0Y2guY29kZWdlbiBhcyB2Ywpmcm9tIHZrZGlzcGF0Y2guY29kZWdlbi5hYmJyZXZpYXRpb25zIGltcG9ydCAqCgpAdmQuc2hhZGVyKCkKZGVmIHNoYWRlcl9leGFtcGxlKGJ1ZmY6IEJ1ZmZbZjMyXSwgYmlhczogQ29uc3RbZjMyXSk6CiAgICB0aWQgPSB2Yy5nbG9iYWxfaW52b2NhdGlvbl9pZCgpLngKICAgIHRpZCA9IHRpZC50b19yZWdpc3RlcigidGlkIikKICAgIHRpZCArPSA1CiAgICBidWZmW3RpZF0gPSAxCgpwcmludChzaGFkZXJfZXhhbXBsZSk=&be=glsl&ss=32&sse=1&wsx=1024&wsy=1024&wsz=64&wi=1024&wcx=65535&wcy=65535&wcz=65535&sm=65536}{Online Demo}}}, label={code:tid-rebind-correct}]
# In Python using vkdispatch
tid = vc.global_invocation_id().x
tid = tid.to_register("tid") 
tid += 5
buff[tid] = 1

# GLSL interpretation of Python code
uint tid = gl_GlobalInvocationID.x;
tid += 5;
buf1.data[tid] = 1;
\end{lstlisting}

This explicit distinction keeps the code-generation model simple and predictable. Expressions remain lightweight and inline by default, while storage-bearing intermediates are introduced only when the user requests them.

For brevity in subsequent code examples, we adopt the following conventions: (1) the optional name string will be omitted from Python code, (2) buffer and object names will be made to match between Python and GLSL for clarity, and (3) the full definition of \texttt{tid} will be abbreviated as \texttt{...}, assuming it is always defined as in Listing~\ref{code:tid-rebind-correct}. Note that in actual vkdispatch output, GLSL variable names do not automatically match Python identifiers unless explicitly named via the register mechanism.

\subsubsection{Updating Register Values}

Once a mutable register has been created, assigning a new value to it requires syntax that emits a shader assignment rather than rebinding the Python name. A Python statement such as \texttt{tid = 5} would only replace the host-side Python reference, losing the connection to the previously declared GPU register. To request an actual assignment in the emitted shader, vkdispatch uses the \texttt{[:]} store syntax, as shown in Listing~\ref{code:tid-rebind-2-correct}.

\begin{lstlisting}[language=VKPython, caption={Register store syntax. {\href{https://sharhar.github.io/vkdispatch/shader_playground.html\#code=aW1wb3J0IHZrZGlzcGF0Y2ggYXMgdmQKaW1wb3J0IHZrZGlzcGF0Y2guY29kZWdlbiBhcyB2Ywpmcm9tIHZrZGlzcGF0Y2guY29kZWdlbi5hYmJyZXZpYXRpb25zIGltcG9ydCAqCgpAdmQuc2hhZGVyKCkKZGVmIHNoYWRlcl9leGFtcGxlKGJ1ZmY6IEJ1ZmZbZjMyXSwgYmlhczogQ29uc3RbZjMyXSk6CiAgICB0aWQgPSB2Yy5nbG9iYWxfaW52b2NhdGlvbl9pZCgpLngudG9fcmVnaXN0ZXIoInRpZCIpCiAgICB0aWRbOl0gPSA1CiAgICB0aWQgKz0gdmMuZ2xvYmFsX2ludm9jYXRpb25faWQoKS55CiAgICBidWZmW3RpZF0gPSAxLjAKCnByaW50KHNoYWRlcl9leGFtcGxlKQ==&be=glsl&ss=32&sse=1&wsx=1024&wsy=1024&wsz=64&wi=1024&wcx=65535&wcy=65535&wcz=65535&sm=65536}{Online Demo}}}, label={code:tid-rebind-2-correct}]
# In Python using vkdispatch
tid = ...
tid[:] = 5
tid += vc.global_invocation_id().y
buff[tid] = 1.0

# GLSL interpretation of Python code
uint tid = gl_GlobalInvocationID.x;
tid = 5;
tid += gl_GlobalInvocationID.y;
buff[tid] = 1.0;
\end{lstlisting}

This again reflects the staged nature of the system: Python name binding and shader assignment are distinct operations, so the API must represent them differently.

\subsubsection{Materializing Intermediate Results}

Because vkdispatch emits code in a single forward pass and does not construct a global optimization IR, it does not automatically perform transformations such as common-subexpression elimination. Reusing a Python variable that holds a symbolic expression therefore causes that expression to be textually inlined at each use site in the emitted shader, as shown in Listing~\ref{code:redundant}.

\begin{lstlisting}[language=VKPython, caption={Redundant computation from expression reuse. {\href{https://sharhar.github.io/vkdispatch/shader_playground.html\#code=aW1wb3J0IHZrZGlzcGF0Y2ggYXMgdmQKaW1wb3J0IHZrZGlzcGF0Y2guY29kZWdlbiBhcyB2Ywpmcm9tIHZrZGlzcGF0Y2guY29kZWdlbi5hYmJyZXZpYXRpb25zIGltcG9ydCAqCgpAdmQuc2hhZGVyKCkKZGVmIHNoYWRlcl9leGFtcGxlKGJ1ZmY6IEJ1ZmZbZjMyXSwgYmlhczogQ29uc3RbZjMyXSk6CiAgICB0aWQgPSB2Yy5nbG9iYWxfaW52b2NhdGlvbl9pZCgpLngudG9fcmVnaXN0ZXIoInRpZCIpCiAgICBuID0gdmMuc2luKHRpZCAqIDAuMSkgCiAgICBtID0gbiAqIDIgKyBuIC8gMyAKICAgIGJ1ZmZbdGlkXSA9IG0KCnByaW50KHNoYWRlcl9leGFtcGxlKQ==&be=glsl&ss=32&sse=1&wsx=1024&wsy=1024&wsz=64&wi=1024&wcx=65535&wcy=65535&wcz=65535&sm=65536}{Online Demo}}}, label={code:redundant}]
# In Python using vkdispatch
n = vc.sin(tid * 0.1) 
m = n * 2 + n / 3 
buff[tid] = m

# GLSL interpretation of Python code
buff[tid] =
  (sin(tid * 0.1) * 2.0) + 
  (sin(tid * 0.1) / 3.0);
\end{lstlisting}

When reuse is performance-relevant, the user can explicitly materialize the expression into a register with \texttt{to\_register()}, causing it to be computed once and reused thereafter, as shown in Listing~\ref{code:redundant-correct}.

\begin{lstlisting}[language=VKPython, caption={Efficient computation using a register. {\href{https://sharhar.github.io/vkdispatch/shader_playground.html\#code=aW1wb3J0IHZrZGlzcGF0Y2ggYXMgdmQKaW1wb3J0IHZrZGlzcGF0Y2guY29kZWdlbiBhcyB2Ywpmcm9tIHZrZGlzcGF0Y2guY29kZWdlbi5hYmJyZXZpYXRpb25zIGltcG9ydCAqCgpAdmQuc2hhZGVyKCkKZGVmIHNoYWRlcl9leGFtcGxlKGJ1ZmY6IEJ1ZmZbZjMyXSwgYmlhczogQ29uc3RbZjMyXSk6CiAgICB0aWQgPSB2Yy5nbG9iYWxfaW52b2NhdGlvbl9pZCgpLngudG9fcmVnaXN0ZXIoInRpZCIpCiAgICBuID0gdmMuc2luKHRpZCAqIDAuMSkudG9fcmVnaXN0ZXIoIm4iKQogICAgbSA9IG4gKiAyICsgbiAvIDMKICAgIGJ1ZmZbdGlkXSA9IG0KCnByaW50KHNoYWRlcl9leGFtcGxlKQ==&be=glsl&ss=32&sse=1&wsx=1024&wsy=1024&wsz=64&wi=1024&wcx=65535&wcy=65535&wcz=65535&sm=65536}{Online Demo}}}, label={code:redundant-correct}]
# In Python using vkdispatch
n = vc.sin(tid * 0.1).to_register()
m = n * 2 + n / 3
buff[tid] = m

# GLSL interpretation of Python code
float n = sin(tid * 0.1);
buff[tid] = (n*2.0) + (n/3.0);
\end{lstlisting}

This makes performance-relevant materialization explicit and user-controlled. Rather than relying on hidden whole-program rewrites, vkdispatch exposes a direct correspondence between the structure of the Python generator and the structure of the emitted shader.

\subsection{Control Flow and Staging Semantics}

The same staging model that changes variable semantics also changes the meaning of control flow. Native Python control-flow statements execute immediately when the kernel function is traced. As a result, they cannot directly represent control flow that is meant to occur later on the GPU.

For example, if a user writes a normal Python \texttt{if} statement whose condition depends on a tracing object, the Python interpreter will attempt to choose a branch during code generation. Only the selected branch would emit code, and the other branch would be lost entirely. To prevent this kind of accidental misuse, vkdispatch raises an exception when tracing objects are used in ordinary Python boolean contexts, as illustrated in Listing~\ref{code:control-flow}.

\begin{lstlisting}[language=VKPython, caption={Erroneous native Python control flow usage. {\href{https://sharhar.github.io/vkdispatch/shader_playground.html\#code=aW1wb3J0IHZrZGlzcGF0Y2ggYXMgdmQKaW1wb3J0IHZrZGlzcGF0Y2guY29kZWdlbiBhcyB2Ywpmcm9tIHZrZGlzcGF0Y2guY29kZWdlbi5hYmJyZXZpYXRpb25zIGltcG9ydCAqCgpAdmQuc2hhZGVyKCkKZGVmIHNoYWRlcl9leGFtcGxlKGJ1ZmY6IEJ1ZmZbZjMyXSwgYmlhczogQ29uc3RbZjMyXSk6CiAgICB0aWQgPSB2Yy5nbG9iYWxfaW52b2NhdGlvbl9pZCgpLngudG9fcmVnaXN0ZXIoInRpZCIpCiAgICBpZiB0aWQgPCAxMDogIyBFeGNlcHRpb24gcmFpc2VkIGhlcmUKICAgICAgICBidWZmW3RpZF0gPSAxLjAKICAgIGVsc2U6CiAgICAgICAgYnVmZlt0aWRdID0gMC4wCgpwcmludChzaGFkZXJfZXhhbXBsZSk=&be=glsl&ss=32&sse=1&wsx=1024&wsy=1024&wsz=64&wi=1024&wcx=65535&wcy=65535&wcz=65535&sm=65536}{Online Demo}}}, label={code:control-flow}]
@vd.shader()
def demo_shader(buff: vc.Buffer[vc.f32]):
  tid = ...

  if tid < 10: # Exception raised here
    buff[tid] = 1.0
  else:
    buff[tid] = 0.0
\end{lstlisting}

To represent device-side control flow, vkdispatch instead provides explicit constructs such as \texttt{vc.if\_block} and \texttt{vc.else\_block}. These use Python context managers to emit the corresponding \texttt{if}, \texttt{else}, and block delimiters directly into the generated shader as the function runs. Listing~\ref{code:control-flow-correct} shows the resulting pattern.

\begin{lstlisting}[language=VKPython, caption={Correct control flow with \texttt{vkdispatch} functions. {\href{https://sharhar.github.io/vkdispatch/shader_playground.html\#code=aW1wb3J0IHZrZGlzcGF0Y2ggYXMgdmQKaW1wb3J0IHZrZGlzcGF0Y2guY29kZWdlbiBhcyB2Ywpmcm9tIHZrZGlzcGF0Y2guY29kZWdlbi5hYmJyZXZpYXRpb25zIGltcG9ydCAqCgpAdmQuc2hhZGVyKCkKZGVmIHNoYWRlcl9leGFtcGxlKGJ1ZmY6IEJ1ZmZbZjMyXSwgYmlhczogQ29uc3RbZjMyXSk6CiAgICB0aWQgPSB2Yy5nbG9iYWxfaW52b2NhdGlvbl9pZCgpLngudG9fcmVnaXN0ZXIoInRpZCIpCiAgICB3aXRoIHZjLmlmX2Jsb2NrKHRpZCA8IDEwKToKICAgICAgICBidWZmW3RpZF0gPSAxLjAKICAgIHdpdGggdmMuZWxzZV9ibG9jaygpOgogICAgICAgIGJ1ZmZbdGlkXSA9IDAuMAoKcHJpbnQoc2hhZGVyX2V4YW1wbGUp&be=glsl&ss=32&sse=1&wsx=1024&wsy=1024&wsz=64&wi=1024&wcx=65535&wcy=65535&wcz=65535&sm=65536}{Online Demo}}}, label={code:control-flow-correct}]
# In Python using vkdispatch
@vd.shader()
def demo_shader(buff: vc.Buffer[vc.f32]):
  tid = ...

  with vc.if_block(tid < 10):
    buff[tid] = 1.0
  with vc.else_block():
    buff[tid] = 0.0

# GLSL interpretation of Python code
uint tid = gl_GlobalInvocationID.x;
if(tid < 10) {
  buff[tid] = 1.0;
} else {
  buff[tid] = 0.0;
}
\end{lstlisting}

Although this syntax is more verbose than native Python control flow, it follows naturally from the single-pass streaming model. Shader control flow must be represented by operations that emit source text, whereas ordinary Python control flow remains available for generation-time logic.

\subsection{Meta-Programming and Specialization}

This syntactic distinction between generation time and execution time is a main strength of vkdispatch. Because ordinary Python executes before the shader is compiled, it can be used to construct specialized kernels programmatically. In effect, Python serves as a lightweight meta-programming language whose output is backend GPU source.

A simple example is loop unrolling, demonstrated in Listing~\ref{code:loop-unroll}. When a Python \texttt{for} loop appears inside a shader generator, the loop runs during code generation, and each iteration emits additional shader statements. The resulting kernel is therefore specialized to the chosen generation-time parameters without requiring a separate compiler optimization pass.

\begin{lstlisting}[language=VKPython, caption={Python \texttt{for} loop meta-programming. {\href{https://sharhar.github.io/vkdispatch/shader_playground.html\#code=aW1wb3J0IHZrZGlzcGF0Y2ggYXMgdmQKaW1wb3J0IHZrZGlzcGF0Y2guY29kZWdlbiBhcyB2Ywpmcm9tIHZrZGlzcGF0Y2guY29kZWdlbi5hYmJyZXZpYXRpb25zIGltcG9ydCAqCgpkZWYgZ2VuZXJhdGVfc2hhZGVyKGxvb3BzOiBpbnQpOgogICAgQHZkLnNoYWRlcigpCiAgICBkZWYgdW5yb2xsZWRfc2hhZGVyKAogICAgICAgICAgICBkYXRhOiB2Yy5CdWZmZXJbdmMuZjMyXSwKICAgICAgICAgICAgb3V0cHV0OiB2Yy5CdWZmZXJbdmMuZjMyXSk6CiAgICAgICAgdGlkID0gdmMuZ2xvYmFsX2ludm9jYXRpb25faWQoKS54LnRvX3JlZ2lzdGVyKCJ0aWQiKQogICAgICAgIGFjY3VtID0gdmMubmV3X2Zsb2F0X3JlZ2lzdGVyKDAuMCkKCiAgICAgICAgZm9yIGkgaW4gcmFuZ2UobG9vcHMpOgogICAgICAgICAgICBhY2N1bSArPSBkYXRhW3RpZCAqIGxvb3BzICsgaV0KICAgICAgICBvdXRwdXRbdGlkXSA9IGFjY3VtCiAgICByZXR1cm4gdW5yb2xsZWRfc2hhZGVyCgpwcmludCgiPT09PT09PT09PT09PT09PT09PT09PT09PT0gU2hhZGVyIHdpdGggMyBsb29wcyA9PT09PT09PT09PT09PT09PT09PT09PT09PSIpCnByaW50KGdlbmVyYXRlX3NoYWRlcigzKSkKCnByaW50KCI9PT09PT09PT09PT09PT09PT09PT09PT09PSBTaGFkZXIgd2l0aCA0IGxvb3BzID09PT09PT09PT09PT09PT09PT09PT09PT09IikKcHJpbnQoZ2VuZXJhdGVfc2hhZGVyKDQpKQ==&be=glsl&ss=32&sse=1&wsx=1024&wsy=1024&wsz=64&wi=1024&wcx=65535&wcy=65535&wcz=65535&sm=65536}{Online Demo}}}, label={code:loop-unroll}]
# In Python using vkdispatch
def generate_shader(loops: int):
  @vd.shader()
  def unrolled_shader(
      data: vc.Buffer[vc.f32],
      output: vc.Buffer[vc.f32]):
    tid = ...
    accum = vc.new_float_register(0.0)

    for i in range(loops):
      accum += data[tid * loops + i]
    output[tid] = accum
  return unrolled_shader

# GLSL interpretation of Python code for loops=3
uint tid = ...
float accum = float(0.0);
accum += data[(tid * 3)];
accum += data[(tid * 3) + 1];
accum += data[(tid * 3) + 2];
output[tid] = accum;

# GLSL interpretation of Python code for loops=4
uint tid = ...
float accum = float(0.0);
accum += data[(tid << 2)];
accum += data[(tid << 2) + 1];
accum += data[(tid << 2) + 2];
accum += data[(tid << 2) + 3];
output[tid] = accum;
\end{lstlisting}

When \texttt{generate\_shader(loops)} is called, the loop in the Python generator executes exactly \texttt{loops} times, and each iteration appends one operation to the emitted shader. The result is a family of kernels specialized to different fixed values of \texttt{loops}. Notice also that for \texttt{loops=4}, vkdispatch automatically replaces the power-of-two multiplication (\texttt{tid * 4}) with an equivalent bit shift (\texttt{tid << 2}), illustrating how lightweight algebraic optimizations are applied directly during code generation. Because specialization occurs through ordinary Python execution, host-side logic and emitted shader code can be interleaved directly, making code generation feel more like standard Python meta-programming than interaction with a compiler-specific staging language.

The same mechanism extends naturally to more complex algorithms. For example, Listing~\ref{code:dft-logic} illustrates how small fixed-size discrete Fourier transform (DFT) kernels can be generated by using ordinary Python logic to choose among different algebraic forms at generation time.

\begin{lstlisting}[language=VKPython, caption={Example Python logic for specialized DFT generation. Constants are shown truncated for brevity; the actual GLSL uses full precision. {\href{https://sharhar.github.io/vkdispatch/shader_playground.html\#code=aW1wb3J0IHZrZGlzcGF0Y2ggYXMgdmQKaW1wb3J0IHZrZGlzcGF0Y2guY29kZWdlbiBhcyB2Ywpmcm9tIHZrZGlzcGF0Y2guY29kZWdlbi5hYmJyZXZpYXRpb25zIGltcG9ydCAqCmltcG9ydCBtYXRoCgojIE51bVB5IGNhbm5vdCBydW4gaW4gYSBicnl0aG9uIGVudmlyb25tZW50CiMgc28gd2UgaGF2ZSB0byByZWltcGxlbWVudCB0aGUgbnAuZXhwIGZ1bmN0aW9uJ3MKIyBjb21wbGV4IGlucHV0IHN1cHBvcnQKZGVmIG5wX2V4cCh6KToKICAgIEEgPSBtYXRoLmV4cCh6LnJlYWwpCiAgICByZXR1cm4gY29tcGxleChBICogbWF0aC5jb3Moei5pbWFnKSwgQSAqIG1hdGguc2luKHouaW1hZykpCgpkZWYgZGZ0X3N0ZXAoUm91dCwgUmluLCBwaGFzZSwgTik6CiAgICBpZiBwaGFzZSA9PSAwOgogICAgICAgIFJvdXQgKz0gUmluCiAgICBlbGlmIHBoYXNlID09IE4gLy8gMiBhbmQgTiAlIDIgPT0gMDoKICAgICAgICBSb3V0IC09IFJpbgogICAgZWxzZToKICAgICAgICB3ID0gbnBfZXhwKC0yaiptYXRoLnBpKnBoYXNlL04pCiAgICAgICAgUm91dCArPSB2Yy5tdWx0X2NvbXBsZXgoUmluLCB3KQoKZGVmIGRmdF9zaGFkZXIoY291bnQ6IGludCk6CiAgICBAdmQuc2hhZGVyKCkKICAgIGRlZiBleGFtcGxlX3NoYWRlcihkYXRhOiB2Yy5CdWZmZXJbdmMuZjMyXSk6CiAgICAgICAgaW5fcmVncyA9IFsKICAgICAgICAgICAgdmMubmV3X2NvbXBsZXhfcmVnaXN0ZXIoMCwgdmFyX25hbWU9ZiJpbntpfSIpCiAgICAgICAgICAgIGZvciBpIGluIHJhbmdlKGNvdW50KQogICAgICAgIF0KICAgICAgICAKICAgICAgICBvdXRfcmVncyA9IFsKICAgICAgICAgICAgdmMubmV3X2NvbXBsZXhfcmVnaXN0ZXIoMCwgdmFyX25hbWU9ZiJvdXR7aX0iKQogICAgICAgICAgICBmb3IgaSBpbiByYW5nZShjb3VudCkKICAgICAgICBdCgogICAgICAgIGZvciBpIGluIHJhbmdlKGNvdW50KToKICAgICAgICAgICAgZm9yIGogaW4gcmFuZ2UoY291bnQpOgogICAgICAgICAgICAgICAgZGZ0X3N0ZXAob3V0X3JlZ3NbaV0sIGluX3JlZ3Nbal0sIChpICogaikgJSBjb3VudCwgY291bnQpCiAgICByZXR1cm4gZXhhbXBsZV9zaGFkZXIKCnByaW50KCI9PT09PT09PT09PT09PT09PT09PT09PT09PSBERlQgd2l0aCAyIGVsZW1lbnRzID09PT09PT09PT09PT09PT09PT09PT09PT09IikKcHJpbnQoZGZ0X3NoYWRlcigyKSkKCnByaW50KCI9PT09PT09PT09PT09PT09PT09PT09PT09PSBERlQgd2l0aCAzIGVsZW1lbnRzID09PT09PT09PT09PT09PT09PT09PT09PT09IikKcHJpbnQoZGZ0X3NoYWRlcigzKSk=&be=glsl&ss=32&sse=1&wsx=1024&wsy=1024&wsz=64&wi=1024&wcx=65535&wcy=65535&wcz=65535&sm=65536}{Online Demo}}}, label={code:dft-logic}]
# In Python using vkdispatch
def dft_step(Rout, Rin, phase, N):
  if phase == 0:
    Rout += Rin
  elif phase == N // 2 and N % 2 == 0:
    Rout -= Rin
  else:
    w = np.exp(-2j*np.pi*phase/N)
    Rout += vc.mult_complex(Rin, w)

# GLSL interpretation of Python code for N=2
vec2 out0 = vec2(0, 0);
out0 += in0;
out0 += in1;

vec2 out1 = vec2(0, 0);
out1 += in0;
out1 -= in1;

# GLSL interpretation of Python code for N=3
vec2 out0 = vec2(0, 0);
out0 += in0;
out0 += in1;
out0 += in2;

vec2 out1 = vec2(0, 0);
out1 += in0;
out1 += vec2(
  fma(in1.x, -0.5, -in1.y * -0.86...),
  fma(in1.x, -0.86..., in1.y * -0.5));
out1 += vec2(
  fma(in2.x, -0.5, -in2.y * 0.86...),
  fma(in2.x, 0.86..., in2.y * -0.5));
# ... etc.
\end{lstlisting}

When such logic is invoked inside a Python generator, the emitted shader depends directly on the fixed problem size and the choices made during generation. For \texttt{N=2}, the resulting code reduces to additions and subtractions; for larger cases such as \texttt{N=3}, the generator emits the additional arithmetic needed for the appropriate phase factors. In this way, specialization is expressed directly in the Python generator rather than introduced later through a separate optimization pipeline. This style of generation is particularly useful for workloads such as FFTs, reductions, and fused kernels, where compile-time structure often depends on small integer parameters, fixed layouts, or user-provided callback logic. In vkdispatch, such specialization arises naturally because Python itself is the generation-time language.

\subsection{FFT Meta-Programming}

We next outline the FFT engine implemented in vkdispatch, which serves as a concrete demonstration of the meta-programming model. The FFT is ubiquitous in signal processing and data analysis, and its speed is a bottleneck for many projects in scientific computing. While its mathematical principles are straightforward, achieving efficient GPU implementations involves substantial complexity: the desired code can change substantially depending on transform size, dimensionality, memory layout, and whether additional operations are fused into the transform. Below, we show how the vkdispatch framework expresses this complex algorithm through runtime code generation. Our FFT engine provides two types of interfaces: one exposing low-level mechanisms for users who need to fuse custom logic into the transform itself, and another with simple predefined transform entry points for routine use. This way, vkdispatch supports both highly specialized generated kernels and conventional library usage within the same system, showing that the lightweight runtime code generation model is expressive enough to support a sophisticated, user-extensible FFT subsystem without relying on a heavyweight compiler framework.

\subsubsection{FFT Engine Design and Planning}

The vkdispatch FFT engine implements a multi-stage, mixed-radix Stockham-style (autosorting) Cooley--Tukey algorithm for 1D transforms, composing multi-dimensional complex and real-to-complex/complex-to-real (RFFT) transforms and convolutions from cached 1D shaders without requiring a separate bit-reversal pass. For a transform of length \(N\), the planner factors \(N\) into primes and greedily groups them into composite register stages, lowering radix-2 factors to specialized butterflies and odd primes (\(P \le 13\)) to unrolled direct DFTs. Candidate per-thread register budgets (starting at 8 complex registers and searching divisors up to 16) are evaluated to minimize inter-stage shared-memory exchanges within device workgroup limits, with even shared-memory row widths padded by one element (when memory permits) to mitigate bank conflicts. To saturate the GPU, multiple transforms are packed into each workgroup up to thread, subgroup-size, and shared-memory limits: contiguous axes assign FFT threads to the workgroup \(x\)-axis and outer batches to \(y\), whereas strided axes pack up to four adjacent inner batches along \(x\) and assign FFT threads to \(y\) to preserve coalesced global memory accesses without a shared-memory transpose.

Twiddle factors \(W_M^k = e^{\pm 2\pi i k/M}\) are handled via two paths. Constant intra-stage and prime-DFT twiddles are evaluated in double precision during code generation, algebraically simplified at multiples of \(\pi/2\), and embedded as literals. Thread-dependent inter-stage twiddles are computed on the fly in registers using GPU \texttt{cos}/\texttt{sin} instructions rather than loaded from lookup tables, avoiding extra memory traffic while maintaining single-precision accuracy consistent with vendor libraries (Section~\ref{sec:accuracy}). Because each 1D transform executes within a single workgroup without a multi-dispatch four-step decomposition, the maximum length is bounded by device shared memory (\(\texttt{max\_shared\_memory} / \text{item\_size}\)) and workgroup thread limits: for \texttt{complex64} data, this caps power-of-two transforms at \(N=4096\) under 32--48~KiB shared-memory limits (e.g., Apple M2 Pro and default Vulkan limits) and \(N=8192\) where 64~KiB is available. Non-power-of-two sizes are supported natively when all prime factors are at most 13 (larger primes are unsupported because Bluestein and Rader algorithms are not implemented), though odd-prime direct DFTs incur higher arithmetic cost than power-of-two butterflies.

\subsubsection{Procedural FFT Construction}

\begin{lstlisting}[language=VKPython, caption={Procedural FFT example. {\href{https://sharhar.github.io/vkdispatch/shader_playground.html\#code=aW1wb3J0IG1hdGgKaW1wb3J0IHZrZGlzcGF0Y2ggYXMgdmQKaW1wb3J0IHZrZGlzcGF0Y2guY29kZWdlbiBhcyB2YwoKTiA9IDY0Cm9tZWdhID0gMi4wICogbWF0aC5waSAvIE4Kc2hhcGUgPSAoTiwpCgp3aXRoIHZkLmZmdC5mZnRfY29udGV4dChzaGFwZSkgYXMgY3R4OgogICAgYXJncyA9IGN0eC5kZWNsYXJlX3NoYWRlcl9hcmdzKFsKICAgICAgICB2Yy5CdWZmZXJbdmMuYzY0XSwgICMgaW5wdXQKICAgICAgICB2Yy5CdWZmZXJbdmMuYzY0XSwgICMgbG93LXBhc3Mgb3V0cHV0CiAgICAgICAgdmMuQnVmZmVyW3ZjLmM2NF0sICAjIGRlcml2YXRpdmUgb3V0cHV0CiAgICBdKQoKICAgIGN0eC5yZWFkX2Zyb21fYnVmZmVyKGFyZ3NbMF0pCiAgICBjdHguZXhlY3V0ZShpbnZlcnNlPUZhbHNlKQogICAgY3R4LnJlZ2lzdGVyX3NodWZmbGUoKQoKICAgIGR4X3JlZ2lzdGVycyA9IGN0eC5hbGxvY2F0ZV9yZWdpc3RlcnMoImR4IikKCiAgICAjIEJyYW5jaCAxOiBHYXVzc2lhbiBsb3ctcGFzcy4KICAgIGZvciBvcCBpbiBjdHgucmVhZHNfaXRlcigpOgogICAgICAgIHJlZyA9IGN0eC5yZWdpc3RlcnNbb3AucmVnaXN0ZXJfaWRdCiAgICAgICAgcmVnX2QgPSBkeF9yZWdpc3RlcnNbb3AucmVnaXN0ZXJfaWRdCgogICAgICAgIGsgPSBvcC5mZnRfaW5kZXhfc2hpZnRlZAogICAgICAgIAogICAgICAgIHJlZ19kWzpdID0gayAqIG9tZWdhICogdmMubXVsdF9jb21wbGV4KHJlZywgMWopCiAgICAgICAgcmVnICo9IHZjLmV4cCgtKGsgKiBrKSAqIDAuNSAvICgxMC4wICogMTAuMCkpCgogICAgIyBJRkZUIGFuZCB3cml0ZSBsb3ctcGFzcyBvdXRwdXQKICAgIGN0eC5leGVjdXRlKGludmVyc2U9VHJ1ZSkKICAgIGN0eC5yZWdpc3RlcnMubm9ybWFsaXplKCkKICAgIGN0eC53cml0ZV90b19idWZmZXIoYXJnc1sxXSkKCiAgICAjIExvYWQgc3BlY3RydW0gYWdhaW4gZm9yIGRlcml2YXRpdmUgb3V0cHV0CiAgICBjdHgucmVnaXN0ZXJzLnJlYWRfZnJvbV9yZWdpc3RlcnMoZHhfcmVnaXN0ZXJzKQoKICAgICMgSUZGVCBhbmQgd3JpdGUgZGVyaXZhdGl2ZSBvdXRwdXQKICAgIGN0eC5leGVjdXRlKGludmVyc2U9VHJ1ZSkKICAgIGN0eC5yZWdpc3RlcnMubm9ybWFsaXplKCkKICAgIGN0eC53cml0ZV90b19idWZmZXIoYXJnc1syXSkKCnByaW50KGN0eC5nZXRfY2FsbGFibGUoKSkK&be=glsl&ss=32&sse=1&wsx=1024&wsy=1024&wsz=64&wi=1024&wcx=65535&wcy=65535&wcz=65535&sm=65536}{Online Demo}}}, label={code:procedural-fft}]
import math
import vkdispatch as vd
import vkdispatch.codegen as vc

N = 64
omega = 2.0 * math.pi / N
shape = (N,)

with vd.fft.fft_context(shape) as ctx:
  args = ctx.declare_shader_args([
    vc.Buffer[vc.c64],  # input
    vc.Buffer[vc.c64],  # low-pass output
    vc.Buffer[vc.c64],  # derivative output
  ])

  # Read Signal
  ctx.read_from_buffer(args[0])
  ctx.execute(inverse=False)
  ctx.register_shuffle()

  # Allocate registers for derivative
  dx_registers = ctx.allocate_registers("dx")

  # Compute low-pass filter and dx
  for op in ctx.reads_iter():
    reg = ctx.registers[op.register_id]
    reg_d = dx_registers[op.register_id]

    k = op.fft_index_shifted

    reg_d[:] = k * omega * vc.mult_complex(reg,1j)
    reg *= vc.exp(-(k * k) * 0.5 / (10.0 * 10.0))

  # IFFT and write low-pass output
  ctx.execute(inverse=True)
  ctx.registers.normalize()
  ctx.write_to_buffer(args[1])

  # Load dx again for derivative output
  ctx.registers.read_from_registers(dx_registers)

  # IFFT and write derivative output
  ctx.execute(inverse=True)
  ctx.registers.normalize()
  ctx.write_to_buffer(args[2])
\end{lstlisting}

For low-level FFT kernel generation, vkdispatch exposes a procedural API built around an FFT context object\footnote{\texttt{ctx.read\_from\_buffer}, \texttt{ctx.write\_to\_buffer}, and \texttt{op.fft\_index\_shifted} are convenience APIs introduced in vkdispatch commit \href{https://github.com/sharhar/vkdispatch/commit/8efd6e28c0d7897a533a5c8a9f939dcb1f26de86}{8efd6e2}, subsequent to the benchmarked release (v0.1.0). All performance measurements reported in Section~\ref{sec:fft} use v0.1.0.}, as shown in Listing~\ref{code:procedural-fft}. In this model, the user explicitly declares shader arguments, loads data into the FFT register layout, executes forward or inverse stages, allocates auxiliary registers, and inserts custom logic between transform stages. The corresponding Python code looks like a generation script for a specialized FFT kernel rather than a simple host-side library call.

This procedural interface is intended in part to serve the same general role that cuFFTDx serves within the CUDA ecosystem: it provides users with direct control over how FFT stages are embedded into a larger generated kernel, making it possible to fuse surrounding operations into the transform rather than treating the FFT as an opaque standalone call. The difference is that here this control is exposed through vkdispatch's Python-based tracing and meta-programming model rather than through CUDA device-side programming alone.

Because the user-written Python executes at generation time while the FFT context methods emit the underlying GPU program structure, custom logic can be inserted directly into the transform pipeline. In Listing~\ref{code:procedural-fft}, the input is loaded into registers and transformed forward; \texttt{ctx.register\_shuffle()} then aligns the register layout from the forward transform's output distribution to the input distribution expected by \texttt{reads\_iter()} and the subsequent inverse stages. Rather than performing a separate global bit-reversal pass, \texttt{register\_shuffle()} simply remaps internal Python register references with zero emitted GPU code when the elements remain within the same thread, and emits a shared-memory exchange only when cross-thread redistribution is required. Once the spectral data are aligned in registers, user code reuses them to produce two different outputs: one branch applies a Gaussian low-pass filter, while another computes a derivative-like quantity by multiplying each Fourier coefficient by its corresponding frequency coordinate. Both outputs are then transformed back, scaled via \texttt{ctx.registers.normalize()}, and written out, all within the same generated FFT kernel.

Of note in Listing~\ref{code:procedural-fft} is the use of the shifted FFT index. Rather than the raw storage index of an element in the transform, this is the FFT index mapped into the conventional signed frequency ordering, where the DC component remains at index \(0\), but the large raw indices at the end of the array are interpreted as negative frequencies. Thus, for a length-\(N\) transform, the final element is treated as \(-1\) rather than \(N-1\), the previous one as \(-2\), and so on. This representation is often the natural one for spectral calculations because it reflects the actual distance from the DC component. Exposing this shifted index directly makes it easier to express physically meaningful spectral operations such as derivatives, radial filters, and frequency cutoffs.

More broadly, this example illustrates the extensibility of the procedural API, as the FFT engine is not limited to a fixed collection of post-processing primitives. Because users are given direct access to transform registers and to FFT-specific metadata such as the shifted frequency coordinates, they can inject custom spectral operations directly into the generated computation. This is useful for workloads such as filtering, differentiation, spectral masking, analytic convolution, and other domain-specific frequency-space manipulations where performance depends on integrating the operation tightly with the transform itself.

\subsubsection{Callback Composition}

\begin{lstlisting}[language=VKPython, caption={Callback FFT example. {\href{https://sharhar.github.io/vkdispatch/shader_playground.html\#code=aW1wb3J0IHZrZGlzcGF0Y2ggYXMgdmQKaW1wb3J0IHZrZGlzcGF0Y2guY29kZWdlbiBhcyB2YwoKZnVsbF9zaGFwZSA9ICg2NCwgNjQsIDY0KQp0cmltbWVkX3NoYXBlID0gKDY0LCAzMiwgNjQpCgpkZWYgcmVtYXBfaW5kZXgoaW9faW5kZXg6IHZjLlNoYWRlclZhcmlhYmxlKToKICAgIHJldHVybiB2Yy51bnJhdmVsX2luZGV4KAogICAgICAgIHZjLnJhdmVsX2luZGV4KAogICAgICAgICAgICBpb19pbmRleCwKICAgICAgICAgICAgdHJpbW1lZF9zaGFwZQogICAgICAgICkudG9fcmVnaXN0ZXIoKSwKICAgICAgICBmdWxsX3NoYXBlCiAgICApCgpAdmQubWFwIApkZWYgaW5wdXRfbWFwKGlucHV0X2J1ZmZlcjogdmMuQnVmZmVyW3ZjLmM2NF0pOgogICAgcmVhZF9vcCA9IHZkLmZmdC5yZWFkX29wKCkKICAgIHJlYWRfb3AucmVhZF9mcm9tX2J1ZmZlcigKICAgICAgICBpbnB1dF9idWZmZXIsCiAgICAgICAgaW9faW5kZXg9cmVtYXBfaW5kZXgocmVhZF9vcC5pb19pbmRleCkKICAgICkKCgp2ZC5mZnQuZmZ0X3ByaW50X3NyYygKICAgICMgLi4uCiAgICBidWZmZXJfc2hhcGU9dHJpbW1lZF9zaGFwZSwKICAgIGlucHV0X21hcD1pbnB1dF9tYXAsCiAgICBpbnB1dF9zaWduYWxfcmFuZ2U9KDAsIDMyKSwKICAgIG91dHB1dF9tYXA9dmQubWFwKAogICAgICAgIGxhbWJkYSBidWZmOiB2ZC5mZnQud3JpdGVfb3AoKS53cml0ZV90b19idWZmZXIoCiAgICAgICAgICAgIGJ1ZmYsCiAgICAgICAgICAgIGlvX2luZGV4PXJlbWFwX2luZGV4KAogICAgICAgICAgICAgICAgdmQuZmZ0LndyaXRlX29wKCkuaW9faW5kZXgKICAgICAgICAgICAgKQogICAgICAgICksCiAgICAgICAgaW5wdXRfdHlwZXM9W3ZjLkJ1ZmZlclt2Yy5jNjRdXQogICAgKQop&be=glsl&ss=32&sse=1&wsx=1024&wsy=1024&wsz=64&wi=1024&wcx=65535&wcy=65535&wcz=65535&sm=65536}{Online Demo}}}, label={code:callback-fft}]
import vkdispatch as vd
import vkdispatch.codegen as vc

full_shape = (64, 64, 64)
trimmed_shape = (64, 32, 64)

# Map indices between the trimmed sub-volume
# and full buffer layout
# flat -> 3D -> flat
def remap_index(io_index):
  return vc.unravel_index(
    vc.ravel_index(
      io_index,
      trimmed_shape
    ).to_register(),
    full_shape
  )

# Using vd.map as a decorator
@vd.map 
def input_map(input_buffer: vc.Buffer[vc.c64]):
  read_op = vd.fft.read_op()
  read_op.read_from_buffer(
    input_buffer,
    io_index=remap_index(read_op.io_index)
  )

# Sparse FFT
vd.fft.fft(
  # ...
  buffer_shape=trimmed_shape,
  input_map=input_map,
  input_signal_range=(0, 32),
  output_map=vd.map(
    lambda buff: vd.fft.write_op()\
                       .write_to_buffer(
      buff,
      io_index=remap_index(
        vd.fft.write_op().io_index
      )
    ),
    input_types=[vc.Buffer[vc.c64]]
  )
)
\end{lstlisting}

For users who do not require full procedural control, the FFT engine also provides a higher-level composition model based on callbacks and mapping functions, as illustrated in Listing~\ref{code:callback-fft}. This interface is integrated directly into the FFT routines exposed by vkdispatch (e.g., \texttt{vd.fft.fft}, \texttt{vd.fft.fft2}, and related variants), allowing users to optionally supply callbacks that modify the logic used during data reads and writes, as well as kernel reads in convolution workflows. 

In Listing~\ref{code:callback-fft}, custom input and output maps use \texttt{remap\_index} to map indices between a trimmed \texttt{(64, 32, 64)} active region and a larger \texttt{(64, 64, 64)} buffer layout, while \texttt{input\_signal\_range=(0, 32)} tells the generator that only the first 32 entries along the transform axis are non-zero. The resulting FFT kernel is therefore specialized not only to the transform size, but also to this sparse, embedded memory layout, avoiding separate cropping or padding passes.

This is still fundamentally a code-generation interface rather than a runtime callback mechanism. The supplied functions do not execute dynamically on the host during FFT execution. Instead, they are evaluated during kernel generation so that specialized addressing and data-movement logic can be emitted directly into the FFT implementation. 

This style of composition is especially useful when the active data region is embedded within a larger tensor, transposed relative to the in-memory layout, or restricted to only part of a domain. By allowing reads and writes to be described in Python and lowered directly into the generated FFT program, vkdispatch avoids forcing the user to surround the transform with separate packing, transposition, or scatter/gather kernels. Instead, these layout adaptations become part of the FFT code-generation process itself.

\section{FFT Engine Performance} \label{sec:fft}

We now describe a series of tests of the vkdispatch FFT implementation, comparing it to established FFT libraries and employing the three different supported backends (Vulkan/GLSL, CUDA, and OpenCL). We first used 1D contiguous convolution as a fundamental baseline for memory-bound performance. Then, we evaluated strided memory access efficiency using 2D convolutions. Finally, we performed 2D padded convolutions, which allow for additional optimization due to their sparsity.

\subsection{Test Methodology}
 
To compare FFT engines across differing APIs (Vulkan, CUDA, OpenCL) and languages (C++, Python) in a way that isolates kernel performance from host-side overhead, we measured performance using wall-clock time, $T_\mathrm{exec}$, for large FFT operations \cite{vkfft}. To also normalize comparisons between standard and fused kernels, we introduce the \textit{algorithmic effective memory bandwidth}, $\mathrm{BW}_\mathrm{eff}$. Unlike physical memory throughput, which measures actual data traversal over the bus, this metric quantifies the processing rate relative to the theoretical memory traffic required by a naive, non-fused baseline. It is defined as
\begin{align}
    \mathrm{BW}_\mathrm{eff} = \frac{M_\mathrm{naive}}{T_\mathrm{exec}},
\end{align}
where $M_\mathrm{naive}$ is the total memory volume (in bytes) transferred by the standard multi-step algorithm. By normalizing against the memory traffic of a naive baseline, this metric allows direct throughput comparisons between implementations with different degrees of kernel fusion and global memory traffic. We note that when a fused kernel reports an effective bandwidth exceeding the theoretical hardware peak of the GPU (e.g., $>894~\mathrm{GiB/s}$, corresponding to 960~GB/s, on an RTX 6000 Ada Generation GPU), it does not imply physical violation of hardware limits. Instead, effective bandwidth values exceeding the hardware peak reflect the fact that optimized implementations can complete the same computation with less global memory traffic than the naive baseline.

\subsubsection{Measurement Protocol}

All benchmarks operated on single-precision complex data (64~bits per element). For each test, we allocated a contiguous $1~\mathrm{GiB}$ ($2^{27}$-element) device buffer, organized as a batch of $2^{27}/N$ independent length-$N$ transforms for 1D benchmarks and $2^{27}/N^2$ independent $N \times N$ transforms for 2D benchmarks (ranging from $2^{21}$ planes at $N=8$ down to $8$ planes at $N=4096$). This large allocation ensured that the working set exceeded the capacity of the GPU's L2 cache at every transform size, minimizing the effects of cache residency across successive iterations and allowing us to evaluate performance on large, streaming workloads. Throughput values in Figures~\ref{fig:fig1_contiguous}--\ref{fig:fig3_padded_conv} are reported in gibibytes per second ($1~\mathrm{GiB} = 2^{30}~\text{bytes}$).

To measure execution time, for each FFT operation the test performed the following sequence 5 times:

\begin{enumerate}

\item \textbf{Warm-up:} 20 iterations of the target operation, followed by a device synchronization.

\item \textbf{Measurement:} 200 iterations of the operation.

\item \textbf{Finalization:} A final device synchronization and timestamp recording.

\end{enumerate}

The total elapsed time was measured from the CPU perspective. Given the magnitude of the workload (processing hundreds of gigabytes of aggregate data), CPU submission overhead was expected to contribute negligibly to the measured execution time. To avoid bias from thermal throttling, the system was thermally equilibrated by an hour-long ``warm up'' before recording each dataset shown below. As a further precaution, vkdispatch was tested last, though this choice did not significantly affect the results.

Figures~\ref{fig:fig1_contiguous}--\ref{fig:fig3_padded_conv} plot the mean effective bandwidth across the five trials. Run-to-run standard deviations are omitted for visual clarity, as they remained below $1\%$ across all runs of our benchmark harness, and below $3\%$ for the standalone cuFFTDx NV sample.

\subsubsection{Baseline Libraries}

To rigorously evaluate the usefulness of vkdispatch, we tested its FFT implementation using all three supported backends (Vulkan/GLSL, CUDA, and OpenCL). We also compared against three established FFT libraries:

\begin{enumerate}

\item \textbf{cuFFT (CUDA Toolkit 12.0):} The industry-standard baseline for non-fused FFT performance on NVIDIA hardware.

\item \textbf{cuFFTDx:} NVIDIA's ``Device Extensions'' library, which is designed specifically to enable device-side kernel fusion. We implemented custom C++/CUDA kernels for all fused and non-fused algorithms using cuFFTDx version 1.5.1 to serve as a reference for fusion performance. Because cuFFTDx provides FFT building blocks rather than a complete end-to-end implementation, the surrounding global-memory access pattern is determined by the user kernel. Accordingly, the reported cuFFTDx results should be interpreted as the performance of our cuFFTDx-based implementations rather than as a library-defined upper bound for every access pattern.

\item \textbf{VkFFT:} A Vulkan-based FFT engine with limited kernel-fusion support. In these benchmarks, VkFFT was tested through the implementation bundled with the vkdispatch Vulkan backend (commit \href{https://github.com/DTolm/VkFFT/commit/e8e6a391288523a5ed03c4a46a79666543e30329}{\texttt{e8e6a391}}), which was the latest upstream revision of the \texttt{develop} branch at the time of benchmarking. Thus, vkdispatch provided the surrounding Vulkan runtime and command-submission infrastructure, while VkFFT was invoked as a specialized backend FFT command.

\end{enumerate}

\subsubsection{NVIDIA Performance States}

NVIDIA defines P0 as the highest performance state, but the effective clock behavior observed in practice depends on both the workload and the driver. On our RTX 6000 Ada test system, CUDA workloads were typically observed operating in P2, whereas the Vulkan implementation ran in P0. On this platform, this difference corresponded to an approximately 500 MHz higher memory clock for Vulkan. Because several of the benchmarks discussed below are sensitive to memory bandwidth, this clock disparity directly affects the measured throughput.

Accordingly, the apparent performance advantage of Vulkan over CUDA in the NVIDIA results is primarily attributable to the driver-selected performance state rather than to an inherent advantage of one programming interface over another. When the Vulkan backend is constrained to the same P2 operating conditions as CUDA, the performance difference between the Vulkan and CUDA/OpenCL implementations largely disappears. We nevertheless report the default, unlocked behavior so that the Vulkan figures reflect out-of-the-box throughput on this hardware. Crucially, because vkdispatch's CUDA backend (\texttt{vkdispatch CU}) executes the exact same generated FFT algorithms in the P2 state alongside cuFFT and cuFFTDx, comparing \texttt{vkdispatch CU} directly against cuFFT and cuFFTDx provides a comparison under the same driver-selected performance state on NVIDIA hardware.

\subsubsection{Reproducibility}

Public repositories containing all scripts and source code used to conduct the benchmarks and generate the figures are available on Zenodo \cite{vkdispatch,vkdispatch_performance_tests,vkdispatch_figures}. The benchmarking framework was designed to run on both Linux and macOS. Running the cuFFT and cuFFTDx benchmarks requires a local CUDA Toolkit installation. The repository also includes scripts that download and execute the benchmark programs distributed with cuFFTDx, which we use as an additional reference point for validating the trends reported below.

\subsubsection{Hardware and Software Environment}
All FFT benchmarks were performed on two distinct hardware and software platforms to ensure our results are not artifacts of a single vendor, architecture, or memory subsystem. The first platform was a Linux server equipped with an NVIDIA RTX 6000 Ada Generation GPU (48~GB VRAM; 960~GB/s [$\approx 894~\mathrm{GiB/s}$] specified peak memory bandwidth), an AMD Ryzen Threadripper PRO 5975WX 32-core CPU, and 512~GB of system RAM, running Ubuntu 22.04 LTS (Linux kernel 5.15.0-113-generic). Experiments on this system used NVIDIA driver 550.90.07, CUDA Toolkit 12.0, Vulkan 1.3 (instance 1.3.280, driver 1.3.277), and OpenCL 3.0 (CUDA 12.4.131), together with Python 3.10.12, vkdispatch 0.1.0, \texttt{cuda-python} 13.2.0, and PyOpenCL 2026.1.2.

The second platform was a 14-inch MacBook Pro (2023) powered by an Apple M2 Pro SoC (10-core CPU, 16-core GPU) with 32~GB of unified memory (200~GB/s [$\approx 186~\mathrm{GiB/s}$] specified peak bandwidth), running macOS 15.7.4 (build 24G517). Because macOS does not provide a native Vulkan driver, Vulkan execution on this platform operated via MoltenVK 1.4.1~\cite{moltenvk} (Vulkan 1.2.334, using the build fetched by vkdispatch~\cite{vkdispatch} with an upstream SPIRV-Cross fix for an Apple Metal shader compiler bug\footnote{Built from \href{https://github.com/sharhar/MoltenVK}{github.com/sharhar/MoltenVK} incorporating Khronos SPIRV-Cross workaround \href{https://github.com/KhronosGroup/SPIRV-Cross/commit/09526c980e5884a8c9c76816873c65c2c222b449}{\texttt{09526c98}}. This workaround strengthens threadgroup memory barriers in the generated Metal shaders to ensure correct execution on affected Apple GPUs, potentially introducing additional synchronization overhead. Both VkFFT and vkdispatch's Vulkan backend use the same modified SPIRV-Cross implementation and are therefore subject to the same workaround, although the precise performance impact may vary with the number and placement of barriers in their respective generated kernels.}) translating Vulkan compute workloads to Metal, alongside Apple's OpenCL 1.2 runtime. The Python environment comprised Python 3.11.4, vkdispatch 0.1.0, and PyOpenCL 2026.1.2.

For the tm2d speed benchmarks (Section~\ref{sec:cryoem}), we additionally used a 15-inch MacBook Air (2023) powered by an Apple M2 SoC (8-core CPU with 4 performance and 4 efficiency cores, 10-core GPU) with 8~GB of unified memory (100~GB/s [$\approx 93.1~\mathrm{GiB/s}$] specified peak bandwidth), running macOS 26.3.1 (a) (build 25D771280a).

\subsubsection{Tested Sizes}

The benchmarks evaluate complex-to-complex power-of-two FFT sizes from $8$ to $4096$ elements, which fit within single-workgroup shared-memory limits for \texttt{complex64} data on both tested platforms and provide a uniform baseline supported across all four libraries and reference sample suites. Focusing on powers of two isolates code-generation efficiency, strided thread-mapping behavior, and kernel-fusion memory savings from library-specific mixed-radix heuristics. While vkdispatch natively supports composite sizes with prime factors up to $13$ via unrolled odd-prime DFT stages (Section~\ref{sec:codegen}), which incur higher arithmetic cost than radix-2 butterflies, convolution and cross-correlation workflows can also pad arbitrary signal dimensions to efficient power-of-two sizes while using vkdispatch's sparse-input callbacks (Section~\ref{sec:padded_conv}) to avoid memory traffic on zero-padded regions.

\subsection{Memory-Bound Baseline: Contiguous Convolution}

\begin{figure*}[t!]
    \centering
    \includegraphics[width=0.9\textwidth]{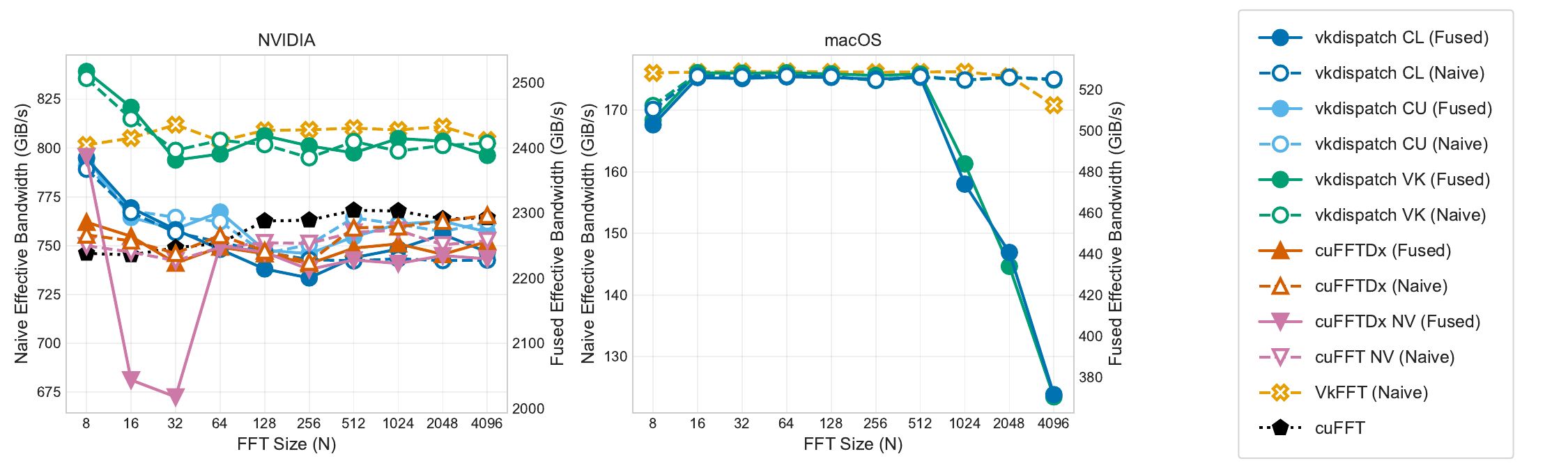}
    \caption{Algorithmic effective bandwidth for 1D scaled convolutions with NVIDIA RTX 6000 Ada (left) and MacBook Pro M2 Pro (right) hardware. The naive implementation bandwidths are plotted on the left ordinates, while the right ordinates are scaled by the theoretical speedup factor ($R_\mathrm{speed}=3$) and plot fused implementation bandwidths. Solid (dashed) lines denote fused (naive) implementations. Their close alignment indicates that the performance gains from fusion are approximately proportional to the reduction in global memory traffic, consistent with bandwidth-limited execution. In the NVIDIA panel, vkdispatch's Vulkan backend achieves approximately $6\%$ higher throughput on average than its CUDA backend for both naive and fused implementations, primarily attributable to the difference in driver-selected performance states (P0 and P2, respectively).}
    \label{fig:fig1_contiguous}
\end{figure*}

The 1D contiguous FFT-convolution benchmark serves as the fundamental baseline for memory-bound performance. For sufficiently large batches of small, contiguous FFTs, global memory bandwidth is expected to be a primary performance constraint. Efficient implementations should therefore approach the sustained memory bandwidth of the device.

To establish this baseline, we replicated the ``1D convolution by a constant scalar'' scenario defined in NVIDIA's cuFFTDx sample suite. In a naive implementation of this scenario, the signal undergoes a forward FFT, a scalar multiplication, and then a reverse FFT. For a signal of size $S$, this results in a total transaction volume of $6S$ bytes (read and write). In a fused implementation, the scalar multiplication is performed in registers between the transform stages, requiring only a single read and write of the signal, reducing the total transfer to $2S$ bytes. For a task limited by global memory bandwidth, the theoretical speedup factor $R_\mathrm{speed}$ from kernel fusion is thus
\begin{equation}
    R_\mathrm{speed} = \frac{6S}{2S} = 3.
\end{equation}

\subsubsection{Performance Analysis}

In Figure~\ref{fig:fig1_contiguous}, we plot $\mathrm{BW}_\mathrm{eff}$ measured for the different implementations. To validate our measurement protocol, Figure~\ref{fig:fig1_contiguous} also includes reference points ``cuFFTDx NV'' and ``cuFFT NV,'' in which we executed NVIDIA's reference code directly, converting their reported average execution time into $\mathrm{BW}_\mathrm{eff}$ (in GiB/s). In the plots, naive implementations use the left ordinate, while the fused ones use the right, which is scaled by the factor $R_\mathrm{speed}$. Close visual overlap between a pair of naive and fused implementations therefore indicates that the observed performance gain is approximately proportional to the reduction in global memory traffic, suggesting that the additional arithmetic performed within the fused kernel does not introduce a dominant performance bottleneck.

We observe that the majority of implementations achieve bandwidths within a narrow window across all FFT sizes. This modest variation is consistent with small differences in runtime overhead and low-level implementation details. One exception is NVIDIA's reference cuFFTDx sample, which achieves lower throughput at FFT sizes 16 and 32 under its default settings. This behavior reflects a design trade-off in cuFFTDx: delegating memory I/O to the user provides maximal flexibility, while default parameter choices may require manual adjustment for specific memory layouts to avoid lower throughput in this benchmark.

For small FFT sizes ($N < 64$), the default sample configuration assigns one thread per full FFT. While this strategy minimizes shared-memory bank conflicts and intra-warp synchronization, it reduces global memory coalescing for this contiguous layout: a single thread reading sequential complex elements generates a strided access pattern that uses memory bandwidth less efficiently in this configuration compared to a cooperative warp load.

In our optimized cuFFTDx implementation (labeled ``cuFFTDx (Fused)''), we explicitly override the elements-per-thread parameter to 4 for these small sizes. This improves global memory coalescing in our implementation, allowing it to maintain throughput comparable to the other optimized implementations across these small transform sizes. This comparison highlights a trade-off between explicit low-level control and automated planning: libraries such as vkdispatch, VkFFT, and cuFFT automatically select resource configurations from the provided memory layout, achieving consistently high effective bandwidth without manual
tuning in this benchmark.

The strong agreement between the scaled fused results and the naive baseline indicates that vkdispatch produces kernels that are close to the hardware's practical memory-bandwidth limit for most problem sizes. On the M2 Pro, however, the fused implementation exhibits a progressive decline in effective bandwidth for transform sizes larger than 512 elements, suggesting that arithmetic throughput or other on-chip resource constraints become increasingly significant relative to global memory bandwidth.

\subsection{Strided Memory Access: 2D Convolution}

\begin{figure*}[t!]
    \centering
    \includegraphics[width=1\textwidth]{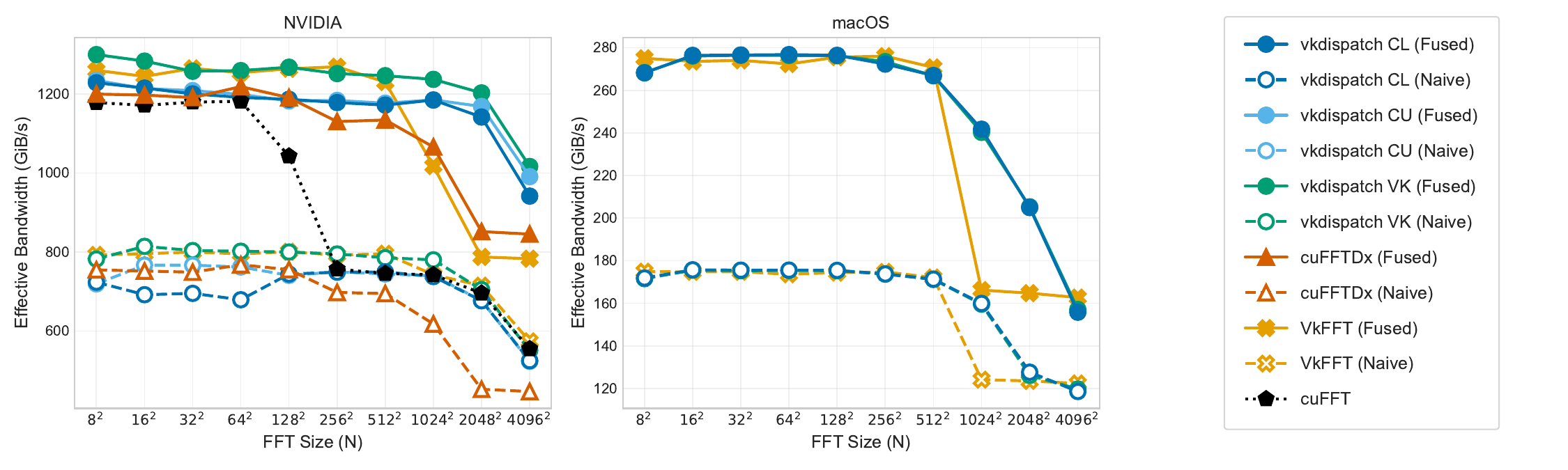}
    \caption{Algorithmic effective bandwidth for 2D convolution implementations with NVIDIA RTX 6000 Ada (left) and MacBook Pro M2 Pro (right) hardware. In the bandwidth-limited regime, kernel fusion increases effective bandwidth relative to the corresponding naive implementations by approximately $1.57\times$, consistent with the predicted reduction in global memory traffic. vkdispatch generally matches or exceeds the throughput of the other tested implementations. At large FFT sizes, effective bandwidth declines, consistent with reduced global memory access efficiency. For small $N$, cuFFT employs a specialized kernel that computes both axes in a single pass using shared memory, reducing global memory traffic to levels comparable to the fused implementations and creating the observed performance increase relative to larger $N$. In the macOS panel, we note that vkdispatch is plotted with both Vulkan and OpenCL backends and the points nearly overlap.}
    \label{fig:fig2_conv}
\end{figure*}

Having established that contiguous FFT performance is primarily bound by global memory bandwidth, we next sought to measure strided memory access efficiency. This benchmark specifically targets the scenario where consecutive FFT elements are non-contiguous in physical memory, a critical performance factor in multi-dimensional signal processing. 

Although isolating a standalone 1D strided FFT along the middle axis of a 3D volume would be a direct microbenchmark, doing so requires non-uniform batch strides (stepping across rows within a 2D plane and jumping by $N^2$ between planes), whereas \texttt{cufftPlanMany} parameterizes batch spacing with a single constant \texttt{idist} stride. To accommodate these cuFFT API constraints for this particular benchmarking setup while maintaining a consistent baseline across all libraries, we employ native 2D transforms, which naturally exercise strided memory access along the secondary axis.

Our test evaluated the batched convolution of a complex 2D signal buffer $X$ with a pre-transformed, Fourier-domain kernel buffer $K$ of identical dimensions ($2^{27}$ elements, i.e., one distinct $N \times N$ kernel per batch element). Allocating a full $1~\mathrm{GiB}$ batched kernel ensures that kernel reads also exceed the L2 cache at small transform sizes rather than remaining cache-resident. To isolate FFT engine performance from artifacts of kernel layout, in all fused implementations $K$ was additionally pre-transposed in memory so that kernel reads during the strided pass were contiguous. This confined the cost of strided global-memory access to operations on the signal buffer. The pre-transposed layout was chosen to accommodate the fused-convolution configuration in VkFFT; we note that vkdispatch supports both transposed and non-transposed kernel layouts, while cuFFTDx, by embedding FFT execution directly within a user-defined CUDA kernel, likewise allows the surrounding global-memory access pattern to be chosen by the application.

For a signal buffer occupying $S$ bytes (with an equally sized batched kernel $K$ of $S$ bytes), the naive implementation requires three distinct global-memory stages: a forward 2D FFT ($4S$: two 1D read--write passes), a pointwise complex multiplication with $K$ ($3S$: reading $X$ and $K$, writing $X$), and an inverse 2D FFT ($4S$), resulting in a total transaction volume of $11S$. In contrast, the fused implementations combine the pointwise kernel multiplication directly with the forward and inverse transforms along the strided axis. This eliminates the intermediate global-memory reads and writes of the full 2D spectrum, reducing the total footprint to $7S$ ($2S$ for the contiguous forward pass, $3S$ for the fused strided pass, and $2S$ for the contiguous inverse pass). The theoretical speedup factor $R_\mathrm{speed}$ is therefore
\begin{equation} \label{eq:R_strided}
    R_\mathrm{speed} = \frac{11S}{7S} \approx 1.57.
\end{equation}

This estimate assumes equal sustained global memory bandwidth for the naive and fused implementations. Measured speedups may exceed or fall below this prediction when differences in memory access efficiency, arithmetic throughput, or other architectural constraints affect the two implementations differently.

\begin{figure*}[t!]
    \centering
    \includegraphics[width=1\textwidth]{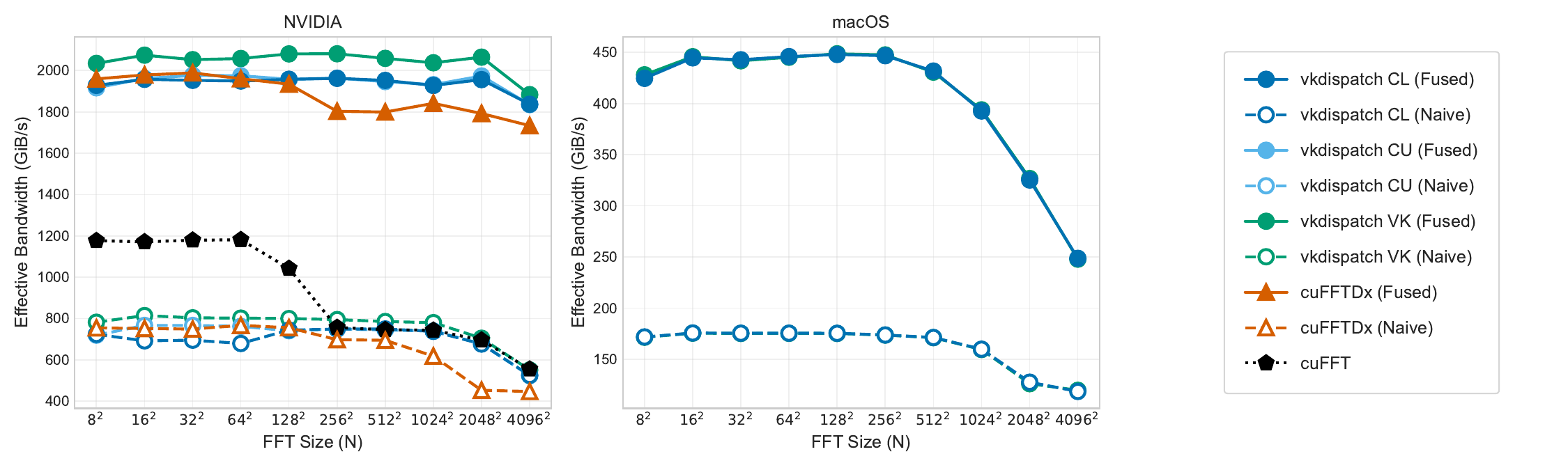}
    \caption{Algorithmic effective bandwidth for padded 2D convolutions with NVIDIA RTX 6000 Ada (left) and MacBook Pro M2 Pro (right) hardware. The significant increase in effective bandwidth of fused kernels approaches or exceeds $R_\mathrm{speed}\approx2.58$, reflecting their ability to skip loading zero-padded regions, a clear advantage over naive full-buffer processing. vkdispatch matches or exceeds alternatives. In the macOS panel, we note that vkdispatch is plotted with both Vulkan and OpenCL backends and the points nearly overlap. For the naive vkdispatch implementations, we reuse the measurements from the non-padded 2D convolution benchmark, since these implementations process the full buffer independently of input sparsity.}
    \label{fig:fig3_padded_conv}
\end{figure*}

\subsubsection{Performance Analysis}
Figure~\ref{fig:fig2_conv} plots $\mathrm{BW}_\mathrm{eff}$ across all implementations. As expected, the fused implementations generally outperform their corresponding naive baselines, with speedups approaching the $1.57\times$ factor predicted by the global memory traffic model. The main exception occurs at the smallest transform sizes, where cuFFT invokes a specialized single-pass shared-memory kernel that computes both 2D axes without an intermediate global-memory round trip, raising its effective bandwidth to levels comparable with the fused implementations. At larger FFT sizes, performance falls as memory coalescing worsens, beginning at 1024 on the M2 Pro and 2048 on the NVIDIA GPU. Even in this regime, however, vkdispatch retains a substantial advantage over our cuFFTDx-based kernels and, in most of the larger strided cases evaluated here, over VkFFT as well.

In the case of cuFFTDx, part of the observed performance difference may arise from the fixed thread-mapping convention of the tested version, which associates the workgroup's $x$-axis with the FFT dimension. For strided 2D transforms, maintaining coalesced global-memory accesses under this mapping requires the kernel to first load the data cooperatively, transpose it through shared memory, and then execute the FFT along the desired dimension. This additional transposition introduces extra shared-memory traffic and synchronization overhead. In contrast, vkdispatch can use an alternative mapping in which the workgroup's $y$-axis is assigned to the FFT computation, allowing favorable global-memory access patterns to be preserved without an intermediate shared-memory transpose.

However, this mapping difference does not appear to fully account for the performance gap observed here. The same shared-memory transposition is also required in the padded-convolution benchmark discussed next, yet the performance difference between our cuFFTDx-based kernels and vkdispatch is substantially smaller in that case. The padded-convolution workload reduces the relative amount of global-memory traffic while retaining the same transposition requirement, suggesting that the larger gap in the non-padded 2D convolution benchmark may instead be related to the global-memory access strategy used in our cuFFTDx implementation. We were unable to isolate the precise cause of this discrepancy during testing and therefore avoid attributing it to an inherent limitation of cuFFTDx. Nevertheless, the result highlights a practical trade-off between the two approaches: because cuFFTDx exposes data movement and memory-access strategy directly to the user for fine-grained control, achieving peak throughput requires greater tuning expertise, and functionally correct implementations can perform less optimally for this workload.

Although the cuFFTDx and VkFFT performance curves have similar shapes, VkFFT appears to use the same general thread-mapping strategy as vkdispatch, so its performance differences likely arise from a separate source. Based on our analysis of the GLSL FFT code generated by vkdispatch and VkFFT, vkdispatch appears to achieve higher performance in these strided cases by using wider workgroups and larger shared-memory tiles. This reduces the number of intermediate shared-memory reorderings and synchronization points required during the transform. Although the precise reasons for VkFFT's choice of decomposition are unclear to the authors of this paper, the wider workgroups and larger shared-memory tiles selected by vkdispatch appear to be advantageous for the large strided transforms considered here.

Overall, these results show that vkdispatch maintains high effective bandwidth even under strided access patterns, comparable with or superior to the other tested libraries.

\subsection{Sparse Inputs: Padded 2D Convolution}
\label{sec:padded_conv} 

Our final benchmark evaluates a sparse-input scenario: a 2D padded convolution in which the active signal is confined to the top-left $\frac{1}{64}$ of the buffer, i.e., a square region of side length $\frac{N}{8}$. In this test, only the input is padded, while the full output over the entire buffer is still required. This memory access pattern is common in cross-correlation workloads such as those in Section~\ref{sec:cryoem}. It is straightforward to implement in vkdispatch, as shown in Listing~\ref{code:callback-fft}, and also in cuFFTDx, where the user has explicit control over memory I/O. VkFFT was excluded from this comparison because its built-in zero-padding mechanism does not support the required access pattern. In VkFFT, a region marked as zero-padded is treated as inactive throughout the transform: reads from that region are skipped, and writes to it are also suppressed.

While the naive approach must process the entire buffer (transferring $11S$ total bytes as in Equation~\ref{eq:R_strided}), the fused implementation exploits input sparsity across its three global-memory passes: (1) the contiguous forward pass transforms only the top $N/8$ active rows, reading only the non-zero $N/8$ entries per row ($\frac{1}{64}S$) and writing full length-$N$ transformed rows ($\frac{1}{8}S$), for $\frac{9}{64}S$ total traffic; (2) the fused strided pass reads only the $\frac{1}{8}S$ non-zero rows along each column, zero-pads in registers, transforms forward, loads the full batched kernel $K$ ($S$), multiplies, transforms back, and writes the full $N \times N$ output ($S$), for $\frac{17}{8}S$ total traffic; and (3) the final contiguous inverse pass reads and writes the full buffer ($2S$). The total memory traffic for the fused padded operation is thus only
\begin{equation}
    \underbrace{\frac{9}{64}S}_{\text{forward}} + \underbrace{\frac{17}{8}S}_{\text{kernel}} + \underbrace{2S}_{\text{inverse}} = \frac{273}{64}S.
\end{equation}

Comparing this to the naive baseline, we derive a theoretical speedup factor $R_\mathrm{speed}$ of
\begin{equation}
    R_\mathrm{speed} = \frac{11S}{\frac{273}{64}S} = \frac{704}{273} \approx 2.58.
\end{equation}

\begin{figure*}[t!]
    \centering
    \includegraphics[width=1\textwidth]{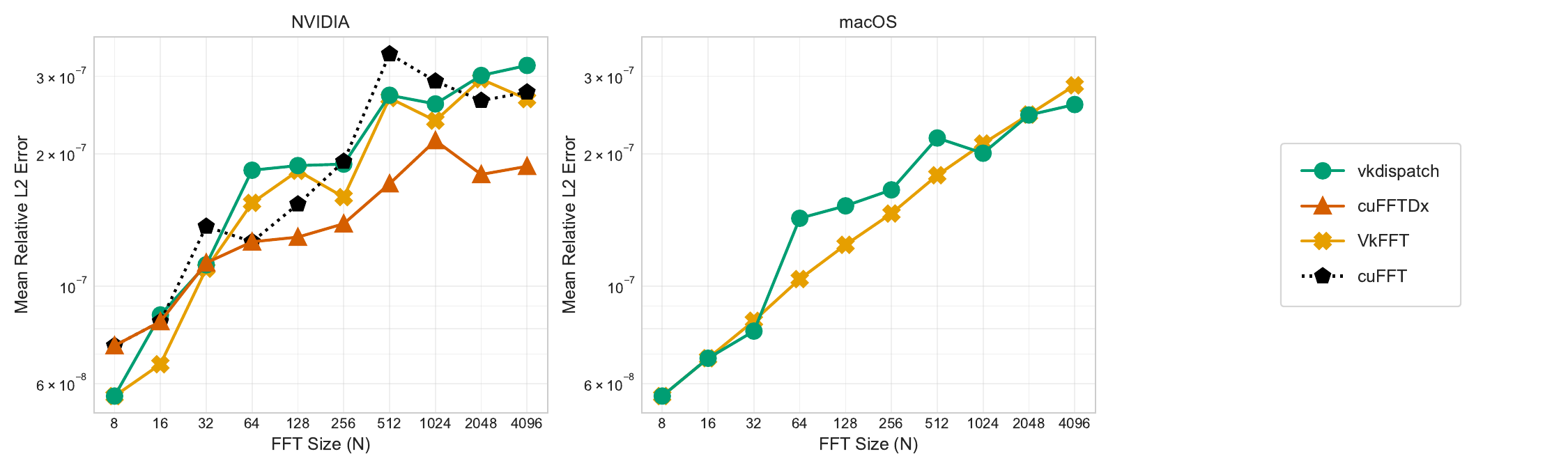}
    \caption{Mean relative $L_2$ error of single-precision batched 1D forward FFTs against a double-precision \texttt{numpy.fft.fft} reference on NVIDIA RTX 6000 Ada (left) and MacBook Pro M2 Pro (right) hardware across five independent random trials. Run-to-run standard deviations are on the order of $10^{-12}$--$10^{-11}$ (smaller than the markers) and are omitted. On each platform, the mean relative errors of the vkdispatch backends differ by less than $0.03\%$ across all tested transform sizes, so only Vulkan is shown.}
    \label{fig:fig4_accuracy}
\end{figure*}

\subsubsection{Performance Analysis}
Figure~\ref{fig:fig3_padded_conv} shows that the fused implementations benefit substantially from sparsity. This effect is especially clear for vkdispatch: on the M2 Pro, the fused implementation delivers roughly a $2.5\times$ speedup over the naive path throughout the memory-bound regime and remains more than $2\times$ faster even at $N=4096$. On the NVIDIA GPU, the effect is stronger still: vkdispatch closely tracks the theoretical speedup at small sizes and continues to scale favorably at large sizes, reaching more than $3\times$ improvement at $N=4096$ as the naive implementation becomes increasingly bandwidth-limited due to a larger share of memory accesses being strided than in the fused case.

Relative to our cuFFTDx-based implementation, vkdispatch also achieves slightly higher throughput on NVIDIA hardware for $256^2$ and larger FFTs, including when using vkdispatch's CUDA backend in the same P2 performance state. In this padded-convolution case, both fused approaches benefit from avoiding global-memory accesses to the padded regions, substantially reducing the contribution of unnecessary memory traffic to the overall runtime. However, our cuFFTDx implementation still requires the same shared-memory transposition used in the non-padded case because its thread-mapping model associates the workgroup's $x$-axis with the FFT dimension. vkdispatch, by contrast, can assign the workgroup's $y$-axis to the FFT computation and avoid this intermediate reordering step. The remaining performance difference is therefore consistent with vkdispatch reducing some of the shared-memory traffic and synchronization overhead associated with this transposition, although the relatively small size of the gap suggests that these costs are secondary once unnecessary global-memory traffic has been removed.

\subsection{Accuracy Comparison}
\label{sec:accuracy}

To evaluate numerical accuracy across the tested FFT engines, we measured the error of batched, in-place, single-precision (\texttt{complex64}) 1D forward complex-to-complex FFTs for power-of-two sizes from $N = 8$ to $N = 4096$ on both hardware platforms. For each size and trial, we generated a contiguous buffer of $2^{25}$ complex elements ($256\text{~MiB}$, comprising $2^{25}/N$ independent 1D transforms) with real and imaginary parts drawn independently from a standard normal distribution, $\mathcal{N}(0, 1)$, and cast to 32-bit floating point. Each implementation transformed the contiguous innermost axis, and its output $\hat{\mathbf{x}}$ was compared against a double-precision (\texttt{complex128}) CPU reference $\mathbf{x}_{\mathrm{ref}}$ computed on the identical input array with \texttt{numpy.fft.fft}.
Both $\hat{\mathbf{x}}$ and $\mathbf{x}_{\mathrm{ref}}$ were represented in double precision before computing the batch-wide relative $L_2$ error,
\begin{equation}
    E_{\mathrm{rel}} = \frac{\|\hat{\mathbf{x}} - \mathbf{x}_{\mathrm{ref}}\|_2}{\max\!\left(\|\mathbf{x}_{\mathrm{ref}}\|_2,\, \epsilon\right)},
\end{equation}
with $\epsilon = 10^{-12}$. Each configuration was evaluated over five independent randomly generated inputs.
Figure~\ref{fig:fig4_accuracy} compares the resulting mean relative $L_2$ error across transform sizes. All implementations fall within the same narrow band expected for single-precision complex arithmetic, ranging from $5.6 \times 10^{-8}$ at $N = 8$ to at most $3.4 \times 10^{-7}$ at larger sizes, with run-to-run standard deviations below $6 \times 10^{-11}$ ($<0.03\%$ of the mean) and gradual error growth consistent with normal floating-point roundoff accumulation. In vkdispatch, the discrete step increases visible at $N=64$ and $N=512$ reflect transitions in the planner's stage decomposition (Section~\ref{sec:codegen}): small transforms execute primarily with compile-time literal twiddles precomputed in double precision, whereas adding multi-thread stages introduces an extra shared-memory exchange and an on-the-fly single-precision GPU \texttt{cos}/\texttt{sin} inter-stage twiddle evaluation. Within vkdispatch, the mean relative errors of the available backends on each hardware platform differ by less than $0.03\%$ across all tested transform sizes. The modest differences between libraries and platforms reflect benign implementation- and hardware-dependent rounding behavior rather than any systematic stability issue. These results demonstrate that vkdispatch achieves numerical accuracy comparable to established single-precision FFT libraries for the tested 1D forward transforms across both hardware platforms.

\section{Case Study: Accelerated 2D Template Matching}  \label{sec:cryoem}

Our original motivation for developing vkdispatch was to accelerate and customize the computational pipeline for two-dimensional template matching (2DTM) in cryo-electron microscopy (cryo-EM). This is a computationally intensive procedure in which the locations and orientations of a target, such as a protein with a known 3D structure, are determined within an experimental cryo-EM image \cite{rickgauer2017}. To achieve this, 2DTM workflows combine the given object $O$ with a forward model of the imaging system, described by the point spread function $P$, to generate a large library of noiseless (2D) template images of the object via the convolution $O*P$. Each template has different values $\theta$ of some model parameters, such as the defocus or magnification of the microscope or the orientation of the object. The templates are cross-correlated with the input image $I$, and a strong peak in the cross-correlation $T_\theta \star I$ at a given pixel constitutes a detection of the target in $I$, with parameter values $\theta$. Because the method typically employs an exhaustive search of the parameter space to find definitive cross-correlation peaks, the size of the template library (and thus the number of cross-correlations) often reaches $10^6$ or more. Via the convolution theorem, 2DTM computation is thus dominated by a large number of FFT operations.

We used the FFT engine introduced in the previous section to implement a lightweight, high-throughput 2DTM computational pipeline as a software package, \textbf{tm2d}\footnote{\url{https://github.com/sharhar/tm2d}}, which reproduces the core 2DTM search formulation~\cite{cistem,giammar2026} and introduces several specialized features powered by vkdispatch. We thus present tm2d here as a systems case study, illustrating how vkdispatch's Python code generation, fused FFT callbacks, custom reductions, and asynchronous Vulkan runtime apply to this modern scientific computing problem.

\begin{table*}[t]
\centering
\caption{2DTM speed benchmarks. In each test, a single device was used on either a MacBook Air (M2) or a Linux workstation (RTX 6000 Ada), searching 316,416 Euler angles ($3.5$\textdegree{} angular sampling, $C_1$ symmetry) for RNA polymerase I (PDB~4C3H \cite{pdb_4c3h}) in simulated images at $1.5$~\AA{}/pixel: $256^2$-pixel images with one centered particle each, and $4096^2$-pixel images with 40 particles each. Batches of images and defocus values were searched to increase the total number of cross-correlations (Xcorrs). Times are the median of 3 trials for $256^2$-pixel images and a single trial for $4096^2$-pixel images, each after a warm-up (30~s and 120~s). Templates were batched 8 per instance, except in the $4096^2$-pixel searches with 8 images or 8 defocus values, which used 7. Each cross-correlation map requires $4096 \times 2049$ \texttt{complex64} elements in its packed real-FFT representation. Consequently, 64 simultaneous maps require 4098 MiB, exceeding the device's Vulkan storage-buffer range, whereas 56 maps fit within this limit. Templates were calculated either as Fourier projections from a 3D volume (Density) or rotated, projected atomic coordinates passed through a blur kernel (Atomic). Constrained searches were restricted to a central $16 \times 16$-pixel window (\texttt{output\_radius}~$= 8$) and were not performed for $4096^2$-pixel images. Code used for benchmarks is publicly available \cite{tm2d,tm2d_perf_test}.}
\label{tab:benchmark_results}

\begin{adjustbox}{max width=\textwidth}
\begin{tabular}{@{}lrrrrr*{4}{rr}@{}}
\toprule
& & & & & &
\multicolumn{2}{c}{Density} &
\multicolumn{2}{c}{Atomic} &
\multicolumn{2}{c}{Density (constrained)} &
\multicolumn{2}{c}{Atomic (constrained)}
\\

\cmidrule(lr){7-8}
\cmidrule(lr){9-10}
\cmidrule(lr){11-12}
\cmidrule(lr){13-14}

Device &
\makecell{Template\\side length} &
\makecell{Image\\side length} &
\makecell{Image\\batch size} &
\makecell{Defocus\\batch size} &
\makecell{Total\\Xcorrs} &
\makecell{Time\\(s)} &
\makecell{Xcorrs/s} &
\makecell{Time\\(s)} &
\makecell{Xcorrs/s} &
\makecell{Time\\(s)} &
\makecell{Xcorrs/s} &
\makecell{Time\\(s)} &
\makecell{Xcorrs/s}
\\
\midrule

M2 & 256 & 256 & 1 & 1 & 316416 & 35.61 & 8885 & 41.27 & 7668 & 32.74 & 9664 & 39.50 & 8010 \\
M2 & 256 & 256 & 1 & 8 & 2531328 & 130.89 & 19340 & 134.69 & 18793 & 88.25 & 28684 & 92.86 & 27260 \\
M2 & 256 & 256 & 8 & 1 & 2531328 & 117.09 & 21618 & 121.14 & 20896 & 77.15 & 32810 & 82.02 & 30862 \\
M2 & 256 & 256 & 8 & 8 & 20250624 & 679.80 & 29789 & 678.12 & 29863 & 458.30 & 44186 & 464.84 & 43565 \\
\midrule
RTX 6000 Ada & 256 & 256 & 1 & 1 & 316416 & 1.09 & 289385 & 1.33 & 238153 & 0.97 & 326515 & 1.21 & 260643 \\
RTX 6000 Ada & 256 & 256 & 1 & 8 & 2531328 & 4.30 & 589257 & 3.90 & 649432 & 1.62 & 1561891 & 1.83 & 1384790 \\
RTX 6000 Ada & 256 & 256 & 8 & 1 & 2531328 & 4.48 & 565641 & 4.22 & 600375 & 1.55 & 1636479 & 1.67 & 1517063 \\
RTX 6000 Ada & 256 & 256 & 8 & 8 & 20250624 & 32.53 & 622488 & 32.85 & 616375 & 7.60 & 2664820 & 7.53 & 2688236 \\
\midrule
RTX 6000 Ada & 512 & 4096 & 1 & 1 & 316416 & 184.75 & 1713 & 184.65 & 1714 & - & - & - & - \\
RTX 6000 Ada & 512 & 4096 & 1 & 8 & 2531328 & 1237.27 & 2046 & 1243.97 & 2035 & - & - & - & - \\
RTX 6000 Ada & 512 & 4096 & 8 & 1 & 2531328 & 1322.18 & 1915 & 1320.16 & 1917 & - & - & - & - \\
RTX 6000 Ada & 512 & 4096 & 8 & 8 & 20250624 & 10580.22 & 1914 & 10517.73 & 1925 & - & - & - & - \\

\bottomrule
\end{tabular}
\end{adjustbox}
\end{table*}

\subsection{Features}

\subsubsection{Speed}

Table~\ref{tab:benchmark_results} reports the performance of tm2d across representative single-particle ($256^2$-pixel) and full-micrograph ($4096^2$-pixel) workloads. For $4096^2$-pixel images and $512^2$-pixel templates on an RTX 6000 Ada GPU, tm2d performs $2\times10^7$ cross-correlations at approximately 1900 per second. For smaller $256^2$-pixel images and templates on the same GPU, batched unconstrained searches exceed $6\times10^5$ cross-correlations per second, completing $2\times10^7$ cross-correlations in about 33 seconds.

This throughput is driven by a set of custom fused kernels implemented in vkdispatch. Each template is generated without the contrast transfer function (CTF, related to the PSF by Fourier transform), normalized, zero-padded, and Fourier transformed along the contiguous axis once, over only the rows it occupies. A fused strided-axis convolution kernel then reads only these rows (e.g., $512$ of $4096$), computes each 1D forward FFT once per fused pass, and retains the spectrum in backup registers. For each image--defocus combination within the pass, the kernel evaluates the CTF on the image's own Fourier grid, multiplies it with the image and template spectra, accumulates the template norm needed for normalization, and performs a strided inverse 1D FFT. To limit the size of the generated kernel, each fused pass processes up to eight image--defocus combinations, repeating the strided forward FFT for each additional pass. The template projection and contiguous forward FFT are thereby shared across all $M \times D$ cross-correlations per template, while the strided forward FFT is shared across up to eight. No separate FFT is needed to normalize the templates. Evaluating the CTF on the image grid rather than in the template box also avoids truncating or aliasing the CTF. Given the template batch size $K$, tm2d chooses $D$ as the largest divisor of the number of defocus values for which the $M \times D \times K$ cross-correlation maps fit in a single device buffer.

A per-pixel reduction kernel then accumulates all $D \times K$ cross-correlations of a batch in registers before updating the running maximum and the compensated-precision sum and sum-of-squares buffers in global memory. To prevent catastrophic cancellation across $10^5$--$10^7$ templates while remaining portable to GPUs without native \texttt{fp64} support (such as Apple Silicon), each running statistic is stored as a high--low pair of \texttt{float32} values updated with remainder tracking to emulate extended-precision accumulation in 32-bit arithmetic. For $4096^2$-pixel images, these buffers far exceed the L2 cache, so searching $D$ defocus values per pass cuts their memory traffic $D$-fold.

Batching amortizes per-template work across more cross-correlations, so its benefit depends on how much of the total cost that work represents. For unconstrained $256^2$-pixel searches, batching either 8 images or 8 defocus values roughly doubles throughput on the RTX 6000 Ada ($2.0$--$2.7\times$) and on the M2 ($2.2$--$2.7\times$); batching both adds little on the RTX ($2.2$--$2.6\times$) but more on the M2 ($3.4$--$3.9\times$). The gain is largest for constrained searches (see below), where most of the inverse FFT is skipped and per-template work dominates: there, 8 images $\times$ 8 defocus values reach $8$--$10\times$ the throughput of a single image and defocus value, or $2.7\times10^6$ cross-correlations per second. For $4096^2$-pixel images, the large inverse FFTs and the per-pixel reduction dominate, and the gains are modest: searching 8 defocus values in one pass raises throughput by $19\%$, and batching 8 images by $12\%$. The two do not combine. With 8 images, the intermediary buffers needed for a single defocus value (8 images $\times$ 7 templates) occupy approximately $3.5~\mathrm{GiB}$ in their packed real-FFT representation, leaving insufficient space for a second defocus value within the device's Vulkan storage-buffer range. Consequently, the 8 defocus values are searched sequentially, yielding approximately the same throughput as image batching alone.

\subsubsection{Atomic Projection}

Existing 2DTM implementations make use of a precomputed object density map, a 3D array that represents the scattering potential of the particle, $O$. From the Fourier transform of this scattering potential (in 3D), 2D projections of the particle are calculated using the projection-slice theorem. One advantage of this approach is that an arbitrary object can be used, such as an experimentally derived volume. More commonly, a forward model is used to generate the 3D density map from a list of atom coordinates. In either case, the map is large in memory (on the order of 1 GiB) and static, meaning that the template shape cannot be modified during the 2DTM process.

We used vkdispatch to develop an alternative approach to generating templates which simply reads a list of atom coordinates and directly computes images $T_\theta$. To do this efficiently, we utilize a GPU kernel that rotates the atom positions in 3D space according to the object orientation, and then uses atomic memory operations to populate a 2D pixel grid such that each pixel in the grid contains the number of nuclei in that pixel. Finally, the point cloud is converted to a scattering potential by convolution with a blurring kernel. This method performs 2DTM at roughly the same speed as the Fourier slicing approach (see Table~\ref{tab:benchmark_results}) while storing only the atom coordinates (0.4~MiB for RNA polymerase I, compared with 1~GiB for its $512^3$-voxel Fourier volume). Additionally, because the object is not represented as a 3D volume, atom coordinates and blur kernels could in principle become parameters $\theta$ of the search. For example, protein motion could be encoded as a transformation of the atom coordinates and varied in a search without calculating or reading any 3D volumes. We note that an atom cloud can be used to approximate multiple atom types or a lower-resolution shape by positioning pseudo-atoms appropriately and modifying the blur kernel as desired. We leave detailed quantification of the effects of pixel-grid discretization and blur kernel choice to future work, but note that the simple implementation in the test presented here yields a normalized cross-correlation of 0.94 between the projected potentials calculated using the atomic and density representations.

\subsubsection{Constrained Search}

The conventional 2DTM workflow does not assume the particle location within the image is known. However, often in cryo-EM a target can be crudely identified and a much smaller image can be extracted which contains the target. This already greatly speeds up calculations, as shown in Table~\ref{tab:benchmark_results}. If it is known that the particle is well-centered in the image, it is also not necessary to perform a complete 2D cross-correlation $T_\theta \star I$ because only the central pixels of the cross-correlation will be examined.

We used vkdispatch to fuse custom input and output mappings directly into both passes of the inverse 2D real FFT (RFFT): the strided-axis convolution writes only the $2r$ rows corresponding to the central search band, and the subsequent contiguous-axis inverse RFFT executes only on those $2r$ rows while writing only the $2r$ central columns (followed by per-pixel reduction over the resulting $2r \times 2r$ window). This eliminates a subsequent cropping step, most of the inverse FFT's memory traffic, and nearly all of its contiguous-axis pass when the target's position is approximately known.

In Table~\ref{tab:benchmark_results}, constraining $256^2$-pixel searches to a central $16 \times 16$-pixel window ($r = 8$~pixels, or $0.39\%$ of the full cross-correlation plane) gains little for a single image and defocus value ($1.04$--$1.13\times$), where per-template work dominates, but is especially effective when batching: on the RTX 6000 Ada it reaches $2.1$--$2.9\times$ the throughput of the unconstrained search when batching images or defocus values, and $4.3\times$ when batching both; on the M2, about $1.5\times$ when batching.
 
\subsubsection{Per-Parameter Reduction}

Typical 2DTM workflows perform a per-pixel reduction of the cross-correlation results, identifying the $\theta$ for which the maximum cross-correlation was achieved in each position (pixel) in the image. While this representation is well-suited to target localization, it discards the dependence of the matching score on the template parameters. Especially in the case that only a single target is in the image, it may be of interest to examine how the matching score varies with orientation, defocus, object conformation, or other parameters ($\theta$) included in the 2DTM search.

In tm2d, we implemented this using a per-parameter reduction, which provides the maximum value of the cross-correlation for each value of $\theta$ in the parameter space. In contrast to per-pixel reduction, spatial position is eliminated during the reduction and the position of the maximum is not retained. vkdispatch enables this operation through a custom GPU map-and-reduce kernel. This type of output can be used to identify not only the best match but also features like peak prominence in the parameter space, coupling between parameters, or local maxima of the cross-correlation within the parameter space.

\subsubsection{Cross-Platform Development}

We highlight that even on a MacBook Air with an M2 chip, a full orientation search of a $256^2$-pixel image completes in under a minute (Table~\ref{tab:benchmark_results}). While this is too slow for processing whole 2DTM data sets, it illustrates that software development for GPU-powered workflows in tm2d can even be done on a personal laptop.

\subsection{Asynchronous Command Dispatch in Single-Particle Searches}
\label{sec:async_tm2d}

Whereas the standalone FFT benchmarks in Section~\ref{sec:fft} operated on $1~\mathrm{GiB}$ buffers specifically to isolate kernel throughput from host-side launch latency, single-particle 2DTM places heavy demands on command submission. Searching 316,416 orientations at $8$ templates per batch requires $39{,}552$ batch iterations, each chaining multiple dependent kernels (template generation and normalization, contiguous and strided FFT passes, and reductions) for well over $10^5$ total dispatches. For $256^2$-pixel boxes on the RTX 6000 Ada, an entire single-image search completes in $0.97$--$1.33$~s (Table~\ref{tab:benchmark_results}), leaving an average wall-clock budget of only a few microseconds per kernel.

At these small box sizes, the short average execution time per kernel makes the pipeline particularly sensitive to host-side command submission overhead. vkdispatch's native C++ runtime (Section~\ref{sec:architecture}) addresses this challenge by decoupling the Python search loop from Vulkan command recording. Lightweight work descriptors are queued from Python while background worker threads record and submit command buffers asynchronously, allowing host-side work to overlap with GPU execution. Per-dispatch parameters that vary across the search, such as CTF parameters, are streamed directly into the command buffer via Vulkan push constants, avoiding separate host-to-device buffer transfers and descriptor updates for these parameters. The measured end-to-end throughput demonstrates that this architecture can sustain a single-digit-microsecond average wall-clock cost per kernel, inclusive of GPU execution, under a realistic multi-kernel dependency graph.

\section{Conclusion}  \label{sec:conclusion}

In this paper, we have introduced vkdispatch as a cross-platform, open-source, performant Python library for GPU computing. We have shown that vkdispatch offers practical solutions to the problems limiting high-performance GPU programming in Python, including asynchronous native command submission, transparent source generation, explicit kernel specialization, and FFT kernel fusion. By applying these techniques to the FFT problem, vkdispatch matches, and on certain fused convolution workloads achieves higher throughput than, our baselines using established GPU FFT libraries such as cuFFT, cuFFTDx, and VkFFT, while remaining inspectable, extensible, and portable across multiple GPU backends. Full open-source access to vkdispatch allows users to implement application-specific optimizations. Here, we demonstrated such optimizations through fused convolution workloads and an accelerated 2D template-matching pipeline for cryo-electron microscopy with several unique features. The results of this paper also present vkdispatch as a general platform for Python-based, cross-platform GPU code generation.

Several practical boundaries define the scope of the current implementation. In the FFT engine, single-workgroup execution limits 1D transform lengths to device shared-memory capacity (up to $N=4096$ or $8192$ for \texttt{complex64} data) and restricts native mixed-radix sizes to prime factors of at most $13$, while the lightweight CUDA and OpenCL layers omit some capabilities of the native Vulkan runtime, such as asynchronous native dispatch, image support, and multi-device execution. Because vkdispatch is open-source and modular, these areas offer natural avenues where the library could be extended in the future: for example, through multi-dispatch four-step decompositions, Bluestein or Rader algorithms for larger primes, broader runtime parity across backends, and systematic benchmarking on discrete AMD and Intel GPUs.

\section*{Acknowledgment}
We thank Jessie Zhang for feedback on vkdispatch and on this manuscript. We thank Bronwyn Lucas and Matthew Giammar for helpful discussions about template matching implementations.

The authors used OpenAI's ChatGPT, Anthropic's Claude, and Google's Gemini to assist with manuscript editing, language refinement, and the clarification of technical explanations. AI-assisted coding tools were also used in the development of the CUDA and OpenCL backends. The GLSL code generator, native Vulkan runtime, and FFT engine were developed almost entirely by hand. All AI-generated code and text were reviewed and verified by the authors, who take full responsibility for the software and the contents of this manuscript.

This work was supported by Chan Zuckerberg Initiative award numbers 2021-234606 and 2025-367757, National Institutes of Health grant R01GM126011 and fellowship F32GM149186, Gordon and Betty Moore Foundation grant 9366, Lawrence Berkeley National Laboratory Directed Research and Development Program grant 25-111, and Cooperative Research and Development Agreement award AWD00004352.

\end{document}